\documentclass[a4paper,11pt]{article}
\pdfoutput=1
\usepackage{jheppub}
\usepackage{amsmath,amssymb,graphicx,orcidlink}

\title{Holographic entanglement entropy in quadratic gravity}

\author[1,2,3]{Ruolin Liu,\,\orcidlink{0009-0003-7385-3071}}
\author[1,4]{Fil Simovic\,\orcidlink{0000-0003-1736-8779}}
\affiliation[1]{Department of Physics and Astronomy, University of Waterloo, 
	Waterloo, ON, N2L 3G1, Canada}
\affiliation[2]{Perimeter Institute  for Theoretical Physics, 31 Caroline Street North, Waterloo, ON, N2L 2Y5, Canada}
\affiliation[3]{Waterloo Centre for Astrophysics, University of Waterloo, Waterloo, ON, N2L 3G1, Canada}
\affiliation[4]{School of Mathematical and Physical Sciences, Macquarie University, Sydney, NSW 2109, Australia}

\emailAdd{r388liu@uwaterloo.ca}
\emailAdd{fsimovic@uwaterloo.ca}

\abstract{We study holographic entanglement entropy in general quadratic gravity in four bulk dimensions. For static, planar metrics described by a single metric function, we show that extremal area surfaces of boundary strip regions only remain extremal under quadratic corrections if the background metric is Einstein, or if it is of constant scalar curvature when the Ricci-squared coupling vanishes. The simplest examples outside of this class are charged backgrounds, for which we determine the entanglement entropy and evaluate the thermal strip $c$-function, considering the background to be fixed. We consider the backreacted geometry as well, using a field redefinition under which the entropy is given by an area, and show that the sign of the correction to the $c$-function depends on which thermodynamic quantities are held fixed and can differ from the fixed-background result. We show that in this setting, the way entanglement changes with higher-curvature corrections is governed mainly by how quadratic terms change the thermodynamic properties of the state, and that a consistent treatment of the bulk solution is essential for interpreting such corrections.}


\begin{document}
	\maketitle
	\raggedbottom
	
	\section{Introduction}
	Entanglement entropy is a central quantity in quantum information and quantum field theory. It gives an operationally meaningful way to distinguish states that local observables cannot and is routinely used to study critical points, topological order, and thermal phase transitions. In holography, it is one of a few quantities that can be calculated on both sides of the correspondence, and its bulk geometric formulation has made it central to the question of how spacetime emerges from a lower dimensional boundary theory. The entanglement entropy of a spatial region within the boundary theory is determined by the area of an extremal surface in the higher dimensional bulk. For static spacetimes this corresponds to the Ryu-Takayanagi (RT) prescription \cite{ryu2006}, whose original form has been extended covariantly \cite{hubeny2007} and can be derived from the gravitational path integral \cite{lewkowycz2013}. This holographic entanglement entropy has further been used to count degrees of freedom across renormalization-group trajectories and to analyze thermal and charged phases of a variety of systems \cite{albash2012,albash2012a,kundu2016}. Commonly, a strip region in the boundary is considered, since its extremal surface depends only on a single function and the rate of change of its corresponding entropy with respect to its scale yields an entropic $c$-function \cite{nishioka2007,myers2012,casini2012,liu2013}. 
	
	This area prescription is true when the bulk gravitational theory is described by the Einstein-Hilbert action, where the entropy is equal to the Wald functional \cite{wald1993} evaluated on the extremal area surface. However, incorporating higher-curvature corrections to the bulk action, which in AdS/CFT capture corrections to the boundary theory beyond the leading large-$\mathcal{N}$ and strong-coupling limits, changes a number of features of the RT framework. First, the entropy functional itself changes. The Wald functional computes the entropy of black holes in higher curvature gravity and is thus a natural candidate, but it is derived for the bifurcation surface of a Killing horizon, whose extrinsic curvature vanishes, while the extremal surfaces relevant for entanglement entropy generally have nonzero extrinsic curvature. The correct functional is obtained from the replica construction \cite{lewkowycz2013} and supplements the Wald functional with extrinsic curvature terms which vanish for Einstein-Hilbert gravity and $f(R)$ theories. Such terms first appeared in the black-hole entropy of Lovelock theories \cite{jacobson1993}, whose use for holographic entanglement entropy was proposed in \cite{hung2011,deboer2011}, and were later derived for general curvature-squared Lagrangians \cite{fursaev2013,dong2014,camps2014} (see also \cite{bhattacharyya2013}). For generic higher-derivative theories, these extrinsic contributions are not unique unless additional assumptions are made about how the conical singularity of the replica construction is regularized \cite{miao2015,dong2018}, but for quadratic gravity they are fully determined and give the entropy functional of Dong and Camps \cite{dong2014,camps2014}. Second, the defining equation for the surface changes from requiring it to extremize the area functional to stationarity of the Dong-Camps entropy functional. A third often overlooked modification arises because the higher-curvature terms themselves change the bulk solution, modifying the background metric used to both determine the extremal surface and evaluate the entropy functional.
	
	In this work we examine how these effects act on the extremal surfaces of boundary strips and how each  contributes to the entanglement entropy. Curvature-squared gravity in four bulk dimensions is a natural setting for this, since its entropy functional is fully determined and only two of its couplings can change the shape of the surface. A natural first question to consider is when the corrections leave the surfaces unchanged. Extremal area (RT) surfaces are known to remain stationary on Einstein backgrounds in four-dimensional conformal gravity and in theories related to Einstein gravity by field redefinitions \cite{alishahiha2014,mohammadimozaffar2016}. We consider the inverse question for a class of planar black-brane geometries, and determine which backgrounds have extremal surfaces that simultaneously extremize the area functional and the Dong-Camps functional. On these backgrounds the entanglement entropy determined by the Dong-Camps functional is just the RT entropy rescaled by a constant factor (up to a topological term). For generic couplings, charged black branes fall outside of this class and are the simplest backgrounds on which quadratic corrections displace the extremal surface, while also describing states at finite charge density. We first study how extremal surfaces of the Dong-Camps functional are displaced relative to their RT counterparts on these fixed  backgrounds at first order in the quadratic coupling. We then use the width dependence of the entropy to define a thermal strip $c$-function and determine how higher-curvature terms change its behavior.
	
	Holding the background fixed isolates the effect that comes from replacing the area functional by the Dong-Camps functional and is useful when solutions for the bulk in the full theory (here quadratic gravity) are not known in closed form. However, the quadratic terms also change the charged solution at the same order in the coupling as the entropy functional. We therefore also construct the corrected solution, using a redefinition of the metric that maps the theory to Einstein gravity coupled to a modified Maxwell field in which the entropy is again given by an area. We compare the entanglement entropy on this corrected background with that of the corresponding state of ordinary Einstein--Maxwell theory with the same value of the two-point function of the stress-tensor, $C_T$. We find that the sign of the correction depends on which thermodynamic quantities are held fixed. For positive coupling, the entanglement entropy increases at fixed energy and charge densities and decreases at fixed temperature and charge density. At fixed temperature and chemical potential, the correction is positive for narrow strips and negative for wide strips. A fixed-background calculation can therefore predict even the wrong sign of the correction.
	
	Our work is organized as follows. In Section~\ref{sec:rigidity} we derive conditions on the metric function under which the RT surface of every strip region also extremizes the Dong-Camps functional, and determine which backgrounds satisfy these conditions. In Section~\ref{sec:surfaces} we consider the charged subset of solutions found in Section~\ref{sec:rigidity} and determine how extremal surfaces are displaced to first-order in the quadratic couplings, taking the backgrounds to be fixed. In Section~\ref{sec:cfunction} we consider the thermal strip $c$-function and show that it is monotonic for RT surfaces, and compute its first-order correction for Dong-Camps surfaces. In Section~\ref{sec:onshell} we instead use a field redefinition to solve the bulk field equations to first order in the quadratic coupling, compute the resulting correction to the entanglement entropy and the $c$-function for different choices of the fixed thermodynamic quantities, and compare with the fixed background result. We also consider the small and large width limits of the $c$-function. We conclude in Section~\ref{sec:conclusions} with comments on future directions. We use metric signature $(-+++)$ and natural units where $k_\text{B}=c=\hbar=1$ throughout.  
	
	\section{Strip regions in quadratic gravity}
	\label{sec:rigidity}
	We begin by considering the general form of Einstein gravity with quadratic	corrections in four bulk dimensions. The action is
	\begin{equation}
		I=\int\mathrm d^4x\sqrt{-g}\left(	\frac{R-2\Lambda_0}{16\pi G}+\lambda_1R^2+\lambda_2R_{\mu\nu}R^{\mu\nu}+\lambda_3R_{\mu\nu\rho\sigma}R^{\mu\nu\rho\sigma}	-\frac14F_{\mu\nu}F^{\mu\nu}\right)\ ,
		\label{action}
	\end{equation}
	where $\Lambda_0=-3/L^2$ is the cosmological constant, $L$ is the AdS radius, and Greek indices run over the four bulk coordinates. The Maxwell field $F_{\mu\nu}$ is required if the charged background is to solve the bulk field equations but will not enter the entropy functional directly. We define the couplings
	\begin{equation}
		\lambda_{13}=\lambda_1-\lambda_3,\qquad \lambda_{23}=\lambda_2+4\lambda_3\ ,
		\label{couplings}
	\end{equation}
	so that the quadratic part of the Lagrangian can be written as
	\begin{equation}
		\lambda_1R^2+\lambda_2R_{\mu\nu}R^{\mu\nu}+\lambda_3R_{\mu\nu\rho\sigma}R^{\mu\nu\rho\sigma}=\lambda_{13}R^2+\lambda_{23} R_{\mu\nu}^2+\lambda_3E_4\ ,
	\end{equation}
	where $E_4=R_{\mu\nu\rho\sigma}^2-4R_{\mu\nu}^2+R^2$ is the Euler density. 
	
	When $\lambda_1=\lambda_2=\lambda_3=0$ the bulk theory is Einstein gravity, for which the entanglement entropy of a boundary region in a time-independent state is given by the area of the minimal surface $\Sigma$ homologous to that region \cite{ryu2006},
	\begin{equation}
		S=\frac1{4G}\int_\Sigma\mathrm d^2x\sqrt h\ ,
		\label{rt}
	\end{equation}
	where $h_{ij}$ is the metric induced on $\Sigma$ and Latin indices label coordinates on $\Sigma$, which is two dimensional in four bulk dimensions.
	
	In curvature-squared gravity, the entropy functional is instead
	\cite{dong2014,camps2014}
	\begin{equation}
		\begin{split}
			S_{\mathrm D}={}&\frac1{4G}\int_\Sigma\mathrm d^2x\sqrt h+4\pi\int_\Sigma\mathrm d^2x\sqrt h\left(2\lambda_1R+\lambda_2\left(R_\perp-\frac12K_aK^a\right)		+2\lambda_3\left(R_{\perp\perp}-K_{aij}K^{aij}\right)\right)\ ,
		\end{split}
		\label{dong-original}
	\end{equation}
	which we refer to this as the Dong-Camps functional and its extremal surfaces as Dong-Camps surfaces. Here the index $a$ labels the two orthonormal vectors normal to $\Sigma$, $K_{aij}$ is the extrinsic curvature of $\Sigma$ along the normal $a$, and $K_a=h^{ij}K_{aij}$ is its trace.  Writing $g_\perp^{\mu\nu}$ for the projector onto the two normal directions, the two curvature projections are
	\begin{equation}
		R_\perp=R_{\mu\nu}g_\perp^{\mu\nu},	\qquad	R_{\perp\perp}=R_{\mu\nu\rho\sigma}	g_\perp^{\mu\rho}g_\perp^{\nu\sigma}\ .
		\label{projections}
	\end{equation}
	Unlike $R$ these depend on the orientation and location of $\Sigma$. The contracted Gauss equation relates the intrinsic Ricci scalar $\mathcal R_\Sigma$ of $\Sigma$ to the bulk curvature and the extrinsic curvature as
	\begin{equation}
		\mathcal R_\Sigma=R-2R_\perp+R_{\perp\perp}+K_aK^a-K_{aij}K^{aij}\ ,
	\end{equation}
	which can be used to eliminate $R_{\perp\perp}-K_{aij}K^{aij}$ from	Eq.~\eqref{dong-original}. Collecting terms with the definitions in Eq.~\eqref{couplings} then gives
	\begin{equation}
		S_{\mathrm D}=\int_\Sigma\mathrm d^2x\sqrt h\bigg(\alpha_0+8\pi\lambda_{13}R+4\pi\lambda_{23} R_\perp-2\pi\lambda_{23} K_aK^a\bigg)+8\pi\lambda_3\mathcal I_E\ ,
		\label{reduced-dong}
	\end{equation}
	where $\alpha_0=1/4G$, and $\mathcal I_E$ is the Euler term of $\Sigma$ together with its boundary completion,
	\begin{equation}
		\mathcal I_E=\int_\Sigma\mathrm d^2x\sqrt h\,\mathcal R_\Sigma+2\int_{\partial\Sigma}k_g\,\mathrm d s+2\sum_i(\pi-\theta_i)=4\pi\chi(\Sigma)\ ,
	\end{equation}
	where $k_g$ is the geodesic curvature of the boundary of $\Sigma$ and $\theta_i$ are its interior angles. The completion is needed since the bulk integral of $\mathcal R_\Sigma$
	by itself is not a topological invariant for a surface with a boundary. Since $\mathcal I_E$ depends only on the topology of $\Sigma$, its variation vanishes (so does the derivative with respect to the strip width we consider later).
	
	From \eqref{reduced-dong} it is then clear that the three couplings of Eq.~\eqref{action}  enter the entropy through only two combinations that can change the shape of the extremal surface, $\lambda_{13}$ and $\lambda_{23}$, with $\lambda_{3}$ being purely topological.

	\subsection{Planar black brane ansatz}
	We now consider background metrics defined by a single function with a planar horizon, of the form
	\begin{equation}
		\mathrm d s^2=\frac{r^2}{L^2}\bigg(-f(r)\mathrm d t^2+\mathrm d x^2+\mathrm d y^2\bigg)+\frac{L^2\mathrm d r^2}{r^2f(r)}\ ,
		\label{planar-r}
	\end{equation}
	where $f(r)\rightarrow 1$ as $r\rightarrow \infty$ and the horizon is the largest positive root of $f(r_h)=0$. We further consider a boundary region at fixed time in the shape of a strip of width $\ell$ in the $x$ direction and extending in the $y$ direction. Its entangling surface is the pair of lines at $x=\pm\ell/2$ and the bulk extremal surface $\Sigma$ homologous to this region is invariant along $y$, so that it is given by a single function $r=r(x)$ that runs from one edge of the strip to the other. $r(x)$ is taken to be symmetric about $x=0$ and has a turning point at $r=r_*$ where it reaches minimal radius. The area density and the Beltrami identity of the area functional then reduce to
	\begin{equation}
		\sqrt h=\frac1{L^2}\sqrt{r^4+\frac{L^4r'^2}{f}}\ ,
		\qquad
		r'^2=\frac{f(r)r^4(r^4-r_*^4)}{L^4r_*^4}\ .
		\label{rt-first-integral}
	\end{equation}
	Surfaces that extremize the area functional \eqref{rt} (RT surfaces) automatically satisfy $K_a=0$, so the $K_aK^a$ term in \eqref{reduced-dong} and its variation vanish on an RT surface and cannot displace the surface at leading order or change the entropy.	The remaining curvature terms are not necessarily stationary however. They are
	\begin{align}
		R&=-\frac{r^2f''+8rf'+12f}{L^2}\ ,\nonumber\\
		U\equiv R^t{}_t=R^r{}_r&=-\frac{r^2f''+6rf'+6f}{2L^2}\ ,\nonumber\\
		V\equiv	R^x{}_{\!x}=R^y{}_{\!y}&=-\frac{rf'+3f}{L^2}\ ,
		\label{ricci-r}
	\end{align}
	and the normal projection of the Ricci tensor is
	\begin{equation}
		R_\perp=U+\frac{Ur^4f+VL^4r'^2}{r^4f+L^4r'^2}\ .
		\label{ricci-projection}
	\end{equation}
	Unlike $R$, this depends on the orientation of the surface whenever $U\neq V$.
	
	\subsection{Constraints on the metric function}
	We now determine conditions under which RT surfaces also extremize the Dong-Camps functional. Varying Eq.~\eqref{reduced-dong} with respect to the shape $r(x)$ of the surface, and evaluating the result on an RT surface after the variation has been taken, gives 
	\begin{equation}
		\begin{split}
			\mathcal P={}&
			\left(4\lambda_{13}r^{6}+3\lambda_{23} r^{6}-\lambda_{23} r_*^{4}r^{2}\right)f'''(r)\\
			&+\left(40\lambda_{13}r^{5}+22\lambda_{23} r^{5}-2\lambda_{23} r_*^{4}r\right)f''(r)\\
			&+\left(80\lambda_{13}r^{4}+28\lambda_{23} r^{4}+12\lambda_{23} r_*^{4}\right)f'(r)=0\ .
		\end{split}
	\end{equation}
	This is linear in $f$ and its derivatives, third order in $r$, and depends on the turning point only through $r_*^4$. Separating the terms that contain $r_*$, we can write this as
	\begin{equation}
		\mathcal P=4\lambda_{13}r^4D_0+\lambda_{23}\left[r_*^4D_1+r^4D_2\right]=0\ ,
		\label{residual}
	\end{equation}
	where
	\begin{align}
		D_0&=r^2f'''+10rf''+20f'\ ,\nonumber\\
		D_1&=12f'-2rf''-r^2f'''\ ,\nonumber\\
		D_2&=28f'+22rf''+3r^2f'''\ .
	\end{align}
	Equation~\eqref{residual} then determines whether a given RT surface also extremizes the full Dong-Camps entropy functional \eqref{dong-original}. We now determine what conditions $f(r)$ should satisfy for this to be true. At fixed coupling (and topology) every surface in this family is stationary for the quadratic entropy functional if and only if
	\begin{equation}
		\lambda_{23} D_1=0,\qquad 4\lambda_{13}D_0+\lambda_{23} D_2=0\ .
		\label{all-width}
	\end{equation}
	To show that these conditions are necessary, consider fixing a radius $r$ and varying the turning point over a range of values $r_*<r$. $\mathcal{P}$ depends linearly on $r_*^4$, so both its coefficients must vanish. Conversely, if Eq.~\eqref{all-width} holds, $\mathcal{P}$ vanishes on every strip. 
	
	When $\lambda_{23}\ne0$, the first condition gives
	\begin{equation}
		f(r)=c_0+c_{-3}r^{-3}+c_4r^4\ .
	\end{equation}
	Asymptotically AdS boundary conditions then require that $c_4=0$ and $c_0=1$ so that
	\begin{equation}
		f(r)=1-\frac{m}{r^3}\ .
	\end{equation}
	This is an Einstein metric within the class of Eq.~\eqref{planar-r} since
	\begin{equation}
		U-V=-\frac{r^2f''+4rf'}{2L^2}=0\ .
	\end{equation}
	On the neutral black brane background, the RT surface of every boundary strip is therefore also a stationary point of the quadratic entropy functional for any value of $\lambda_{13}$ and $\lambda_{23}$, and the entropy will simply be rescaled by a constant factor, up to the topological term. 
	
	When $\lambda_{23}=0$ and $\lambda_{13}\ne0$, only $D_0$ remains in the condition $\mathcal P=0$. Since $R'=-D_0/L^2$ this means that the scalar curvature is constant and $f(r)$ now has the form
	\begin{equation}
		f(r)=1-\frac{m}{r^3}+\frac{\nu}{r^4}\ ,
		\label{rn-type}
	\end{equation}
	where $\nu$ is an integration constant whose identification with the square of the charge requires the Maxwell equations. For this metric \eqref{residual} reduces to
	\begin{equation}
		\mathcal P_{\rm RN}=\frac{32\lambda_{23}\nu}{r^5}(r_*^4-r^4)\ ,
	\end{equation}
	so any nonzero charge $\nu$ prevents RT surfaces from remaining stationary points of \eqref{dong-original} when $\lambda_{23}\ne0$. $\mathcal{P}$ vanishes at the turning point but is non-zero elsewhere on the surface. For other metric functions, the area and Dong-Camps surfaces both exist but are not the same.
	
	Finally, if both $\lambda_{13}$ and $\lambda_{23}$ vanish then the only correction remaining is the Euler term and $f$ is unconstrained.

	\section{Extremal surfaces for charged backgrounds in quadratic gravity}
	\label{sec:surfaces}
	We now consider the charged background of \eqref{rn-type} and find the extremal surfaces of the Dong-Camps functional to first order in the coupling, treating the background as fixed. In Sec.~\ref{sec:onshell} we include the change of the background and compare the two calculations.
	\subsection{Fixed-background functional}
	We first change to the coordinate $z=L^2/r$ in which the AdS boundary is at $z=0$ and the horizon is at $z_h=L^2/r_h$, and we write the turning point of Eq.~\eqref{rt-first-integral} as $z_*=L^2/r_*$. In the coordinates $(t,z,x,y)$ the charged metric \eqref{rn-type} reads
	\begin{equation}
		\mathrm d s^2=\frac{L^2}{z^2}\left(-f_q(z)\mathrm d t^2+\frac{\mathrm d z^2}{f_q(z)}+\mathrm d x^2+\mathrm d y^2\right),
		\quad f_q(z)=1-(1+q)u^3+qu^4,\quad u=\frac z{z_h}\ ,
		\label{rn-z}
	\end{equation}
	with $q=\nu/r_h^4$, and with $m=(1+q)r_h^3$ determined by $f(r_h)=0$. We take $0\le q<3$, for which the horizon is non-extremal \cite{chamblin1999}. The temperature is	$T_0=(3-q)/(4\pi z_h)$ and the label ``RT'' refers to the minimal area surface in this metric.
	
	The strip surface $\Sigma$ of Sec.~\ref{sec:rigidity} is $z=z(x)$ at fixed $t$, with tangent vectors $\partial_y$ and $\partial_x+z'\partial_z$, where a prime denotes $\mathrm d/\mathrm d x$. Its two unit normals, one timelike and one spacelike, have components
	\begin{equation}
		n_{(t)}^\mu=\left(\frac{z}{L\sqrt{f_q}},\,0,\,0,\,0\right),\qquad
		n_{(s)}^\mu=\left(0,\,-\frac{zf_q}{L\sqrt{f_q+z'^2}},\,\frac{zz'}{L\sqrt{f_q+z'^2}},\,0\right)\ ,
	\end{equation}
	so that the projector of Eq.~\eqref{projections} is $g_\perp^{\mu\nu}=-n_{(t)}^\mu n_{(t)}^\nu+n_{(s)}^\mu n_{(s)}^\nu$. The induced metric has components $h_{xx}=(L^2/z^2)(1+z'^2/f_q)$ and $h_{yy}=L^2/z^2$, so Eq.~\eqref{rt-first-integral} becomes
	\begin{equation}
		\sqrt h=\frac{L^2}{z^2}\sqrt{1+\frac{z'^2}{f_q}}\ ,
		\qquad
		z'^2=f_q(z)\left(\frac{z_*^4}{z^4}-1\right)\ .
		\label{area-z}
	\end{equation}
	For the metric \eqref{rn-z} the curvatures~\eqref{ricci-r} are $R=-12/L^2$, $U=-(3+qu^4)/L^2$ and $V=-(3-qu^4)/L^2$, and~\eqref{ricci-projection} gives
	\begin{equation}
		R_\perp=-\frac{1}{L^2}\left(6+\frac{2qu^4f_q}{f_q+z'^2}\right)\ .
		\label{rperp-z}
	\end{equation}
	The constant term rescales the area term of the entropy. The second term depends on the orientation of $\Sigma$ through $z'$. It vanishes for $q=0$, in agreement with Sec.~\ref{sec:rigidity}, and for $q\neq0$ it displaces the Dong-Camps surface away from the RT surface as we will show in Sec.~\ref{sec:displacement}.
	
	On a static surface in the metric \eqref{rn-z} the extrinsic curvature along $n_{(t)}$ vanishes, so $K_aK^a=K^2$, where $K$ is the trace of the extrinsic curvature along $n_{(s)}$. We therefore have
	\begin{equation}
		K=\frac{zf_q}{L\,(f_q+z'^2)^{3/2}}\Big(z''-G(z,z')\Big),\quad\text{where}\quad  
		G(z,z')\equiv\frac{f_{q,z}}{2f_q}\,z'^2-\frac{2(f_q+z'^2)}{z}\ ,
		\label{z-geometry}
	\end{equation}
	and $f_{q,z}\equiv\mathrm d f_q/\mathrm d z$. Differentiating the second equation in~\eqref{area-z} gives $z''=G(z,z')$, so the RT surfaces are exactly the surfaces with $K=0$.
	
	Inserting $R=-12/L^2$ and~\eqref{rperp-z} into~\eqref{reduced-dong}, the terms that multiply $\sqrt h$ with a constant coefficient combine into
	\begin{equation}
		\alpha=\alpha_0-\frac{96\pi\lambda_{13}+24\pi\lambda_{23}}{L^2}=\frac{1}{4G}-\frac{96\pi\lambda_1+24\pi\lambda_2}{L^2}\ ,
	\end{equation}
	which is independent of $\lambda_3$. Writing $L_y$ for the length of the strip in the $y$ direction, the entropy functional on this background is then
	\begin{equation}
		S_{\mathrm D}
		=8\pi\lambda_3\mathcal I_E+L_y\int_{-\ell/2}^{\ell/2}{\mathcal L(z,z',z'')}\,\mathrm d x,
		\qquad
		{\mathcal L}=\alpha\sqrt{h}\left[1-g_{23}\left(
		\frac{2qu^4f_q}{f_q+z'^2}+\frac12 L^2 K^2\right)\right]\ ,
		\label{factorizedlag}
	\end{equation}
	where
	\begin{equation}
		g_{23}=\frac{4\pi\lambda_{23}}{\alpha L^2}\ .
	\end{equation}
	Therefore the coefficient $\alpha$ multiplies the whole functional, and $g_{23}$ is the only coupling that changes the shape of the surface.
	
	The equation for the surface $r(x)$, or equivalently $z(x)$, is given by the Euler--Lagrange equation of $\mathcal L$,
	\begin{equation}
		E[z]\equiv{\mathcal L}_{,z}
		-\frac{\mathrm d}{\mathrm d x}{\mathcal L}_{,z'}
		+\frac{\mathrm d^2}{\mathrm d x^2}{\mathcal L}_{,z''}=0\ ,
		\label{lagrangian-full-shape}
	\end{equation}
	where ${\mathcal L}_{,z}=\partial\mathcal L/\partial z$, and similarly for $z'$ and $z''$. Since $\mathcal L$ depends on $z''$ through $K^2$, this equation is fourth order when $g_{23}\ne0$, and it reduces to $z''=G(z,z')$ when $g_{23}=0$. If Eq.~\eqref{action} were treated as an exact theory, we would solve this fourth-order equation at finite coupling which requires four boundary conditions. If instead Eq.~\eqref{action} is treated as an effective theory, as we argue in Sec.~\ref{sec:onshell}, only the first-order effect of the coupling is meaningful. Expanding \eqref{lagrangian-full-shape} to first order gives a second-order equation for the displacement of the surface, which we derive below. We take the second point of view in the main text. In Appendix~\ref{app:nonlinear} we solve the fourth-order equation at finite coupling on the fixed background and use the solutions as a numerical check of the first-order expansion.

	\subsection{First-order displacement}
	\label{sec:displacement}
	We now construct perturbative solutions to~\eqref{lagrangian-full-shape} to leading order $g_{23}$. We consider a finite cutoff $z=z_{\mathrm{UV}}$ for the surfaces near the boundary. We let $z_{\mathrm D}(x)$ be the Dong-Camps surface of a strip of width $\ell$ that ends at this cutoff, and let $z_0(x)$ be the RT surface with the same width and cutoff, so that $z_0''=G(z_0,z_0')$. We expand $z_{\mathrm D}(x)$ in $g_{23}$ as
	\begin{equation}
		z_{\mathrm D}(x)=z_0(x)+g_{23}\eta(x)+O(g_{23}^2)\ ,
		\label{expansion}
	\end{equation}
	so that $\eta(x)$ represents the first-order displacement of the surface. To obtain the equation for $\eta(x)$ we separate \eqref{factorizedlag} into the area term $\mathcal L_{\rm area}=\alpha\sqrt h$, the Ricci term $\mathcal L_R=-\alpha\sqrt h\,2qu^4f_q/(f_q+z'^2)$ and the extrinsic curvature term $\mathcal L_K=-\tfrac12\alpha L^2\sqrt h\,K^2$ so that
	\begin{equation}
		\mathcal L=\mathcal L_{\rm area}+g_{23}\left(\mathcal L_R+\mathcal L_K\right)\ .
	\end{equation}
	The Euler--Lagrange equation \eqref{lagrangian-full-shape} is linear in $\mathcal L$, so $E=E_{\rm area}+g_{23}\left(E_R+E_K\right)$ with
	\begin{equation}
		E_{\rm area}[z]=-\frac{\alpha L^2\sqrt{f_q}}{z^2(f_q+z'^2)^{3/2}}\Big(z''-G(z,z')\Big)\ .
		\label{E-area}
	\end{equation}
	Since $z_0$ represents the RT surface we automatically have $E_{\rm area}[z_0]=0$. We also have that $E_K[z_0]=0$ since every term of $E_K$ contains $K$, $K'$ or $K''$, and $K$ vanishes on $z_0$. Then, inserting~\eqref{expansion} into~\eqref{E-area} gives
	\begin{equation}
		E_{\rm area}[z_0+g_{23}\eta]=-g_{23}\,\frac{\alpha L^2\sqrt{f_q}}{z_0^2(f_q+z_0'^2)^{3/2}}
		\Big(\eta''-G_{,z'}\,\eta'-G_{,z}\,\eta\Big)+O(g_{23}^2)\ ,
	\end{equation}
	where $G_{,z}$ and $G_{,z'}$ are evaluated at $(z_0,z_0')$, and we have used the fact that $z_0''-G(z_0,z_0')=0$. Collecting terms of order $g_{23}$ in $E_{\rm area}[z_{\mathrm D}]+g_{23} E_R[z_{\mathrm D}]+g_{23} E_K[z_{\mathrm D}]=0$ then gives a second-order linear equation for the displacement,
	\begin{equation}
		\eta''(x)-G_{,z'}\,\eta'(x)-G_{,z}\,\eta(x)
		=-\frac{16q}{z_h^4}z_0^3z_0'^2,
		\qquad \eta'(0)=0,\quad \eta(\ell/2)=0\ ,
		\label{linearized}
	\end{equation}
	where
	\begin{equation}
		G_{,z'}=z'\left(\frac{f_{q,z}}{f_q}-\frac{4}{z}\right),\qquad
		G_{,z}=\left(\frac{f_{q,zz}}{2f_q}-\frac{f_{q,z}^2}{2f_q^2}\right)z'^2-\frac{2f_{q,z}}{z}+\frac{2\left(f_q+z'^2\right)}{z^2}\ ,
	\end{equation}
	and the boundary conditions follow from the symmetry of the surface ($z'(0)=0$) and from fixing its endpoint at the cutoff ($z(\ell/2)=z_{\mathrm{UV}}$). The right side of Eq.~\eqref{linearized} comes only from the orientation-dependent part of $R_\perp$ and vanishes at $q=0$, in which case $\eta=0$.
	
	\begin{figure}[h]
		\centering
		\hspace{1cm}\includegraphics[width=0.7\textwidth]{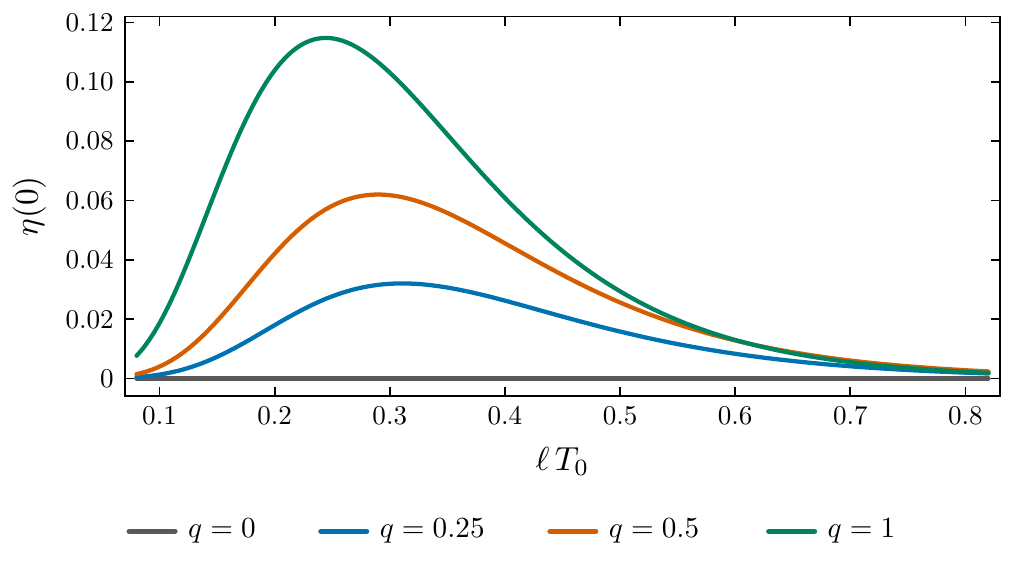}
		\caption{First-order change in the turning point, $\eta(0)$, as a function of $\ell T_0$ for $q=0,0.25,0.5,1$, with $L=z_h=1$ and $z_{\mathrm{UV}}=0.04$. The curves are obtained from  equation~\eqref{linearized}, solved at intervals of $0.01$ in $\ell T_0$ and interpolated.}
		\label{fig:turning-point}
	\end{figure}
	
	In Figure~\ref{fig:turning-point} we show how the first-order displacement of the turning point, $\eta(0)=\partial z_*/\partial g_{23}|_{g_{23}=0}$, behaves as a function of charge and strip width. For each width we solve the RT equation $z_0''=G(z_0,z_0')$ and Eq.~\eqref{linearized} numerically at the cutoff $z_{\mathrm{UV}}=0.04$, with $L=z_h=1$. Since the boundary theory is scale invariant, the width enters only through $\ell T_0$, so we compare different charges at the same $\ell T_0$. For $q=0$ the source vanishes and $\eta(0)=0$. For the charged cases, $\eta(0)$ is positive over the range considered, is largest at intermediate widths, and decreases as the turning point approaches the horizon. 
    
	We have also checked the result of the first-order expansion using numerical solutions of the full fourth-order equation at finite coupling (see Appendix \ref{app:nonlinear}). Although the extremal surface moves at first order in $g_{23}$, we will see in the next section that this displacement contributes to the entanglement entropy only at second order, so the first-order correction to the entropy can simply be evaluated on the RT surface without first determining the position of the new surface by solving for $\eta$.

	\section{Thermal \texorpdfstring{$c$}{c}-function of strip regions}
	\label{sec:cfunction}
	
	We now examine how the strip entropy depends on the width $\ell$ of the boundary region. The main contribution to the entanglement entropy $S$ of a strip is due to a divergent area term set by the cutoff. However, its derivative with respect to the width is finite and independent of the cutoff, and gives a measure of how the entanglement across the region changes when examined at larger scales. Appropriately normalized, this derivative defines an entropic $c$-function, i.e. a scale-dependent measure of the degrees of freedom contributing at scale $\ell$ \cite{ryu2006a}. In vacuum, holographic RG flows dual to Einstein gravity that satisfy the null energy condition cause this quantity to decrease from its ultraviolet to its infrared value as $\ell$ increases, consistent with the $c$- and $F$-theorems \cite{myers2012}. In a thermal state (as we consider here) there is no RG flow, however a scale is nevertheless introduced by the temperature $T$. At widths large relative to the inverse temperature ($\ell\geq 1/T$), the  thermal entropy dominates and the $c$-function increases with $\ell$, while at small widths the vacuum entropy dominates, so the quantity follows the transition from vacuum entanglement to thermal entropy. When higher curvature corrections are included, the surface, the entropy functional, and its short-distance normalization all change, and it is unclear whether this qualitative behavior persists. We show below that the $c$-function of RT surfaces increases with width whenever the metric function decreases towards the horizon, and in Sec.~\ref{sec:limits-monotonic} that the first-order corrected charged solution has this property.

	\subsection{Definition and RT surfaces}
	\label{sec:cfunction-area}
	We first define the $c$-function for RT surfaces in metrics of the form \eqref{planar-r} and show that it increases with width as long as $f'(r)>0$ outside the horizon. We then calculate the first-order correction for the Dong-Camps surfaces of Sec.~\ref{sec:surfaces} on a fixed, charged background. For a strip in a three-dimensional boundary theory, we consider the entropic $c$-function of \cite{nishioka2007,myers2012,cartwright2022},
	\begin{equation}
		C(\ell)=\beta\,\frac{\ell^2}{L_y}\frac{\mathrm d S}{\mathrm d\ell}\ ,
	\end{equation}
	where $\beta$ is a normalization constant. It is fixed by considering the pure AdS background, where $R_\perp$ is constant and $K=0$ on the RT surfaces, so that the functional \eqref{factorizedlag} reduces to $\alpha$ times the area. In this case the width is easily determined and $C$ becomes independent of $\ell$. The choice
	\begin{equation}
		\beta=\frac{\Gamma(1/4)^2}{4\pi\,\Gamma(3/4)^2}\approx0.6966\ ,
		\label{beta}
	\end{equation}
	then fixes the value to be $C=\alpha L^2$. We work with
	\begin{equation}
		\bar C=\frac{C}{\alpha L^2}\ ,
	\end{equation}
	which removes the coupling dependence of the area term, so that $\bar C\to1$ at short distances for any value of the couplings. In a three-dimensional CFT the vacuum strip entropy contains a universal term $-\kappa L_y/\ell$, so that $C=\beta\kappa$. In Einstein gravity $\kappa$, the sphere free energy $F_{S^3}$ and the coefficient of the stress-tensor two-point function $C_T$ are all proportional to $L^2/G$, and each can be used to count degrees of freedom. In the quadratic theory \eqref{action}, $\kappa$ and $C_T$ are rescaled by the same factor $4G\alpha$ \cite{bueno2021}, so normalizing by $\alpha L^2$ is equivalent to normalizing by $C_T$. The sphere free energy receives an additional contribution from the Euler term. In higher dimensions, or with other higher-curvature terms, the three quantities are generally corrected differently.

	For the RT surfaces, $\mathcal L_{\rm area}=\alpha\sqrt h$ does not depend on $x$ explicitly, so
	\begin{equation}
		\mathcal L_{\rm area}-z'\frac{\partial\mathcal L_{\rm area}}{\partial z'}=\frac{\alpha L^2}{z^2\sqrt{1+z'^2/f_q}}=\frac{\alpha L^2}{z_*^2}
		\label{rt-beltrami}
	\end{equation}
	is constant along the surface. Its value is given by evaluating it at the turning point ($z'=0$) and solving~\eqref{rt-beltrami} for $z'^2$, which just gives the second equation of~\eqref{area-z}. For a Lagrangian with fixed endpoints, the derivative of the on-shell action with respect to the position of the endpoint equals this constant (the Hamilton--Jacobi relation), and the two ends of the strip each move by $\mathrm d\ell/2$, so 
	\begin{equation}
		\dfrac{1}{L_y}\,\dfrac{\mathrm d S_{\mathrm{RT}}}{\mathrm d\ell}=\dfrac{\alpha L^2}{z_*^2}
	\end{equation}
	Integrating the second equation of Eq.~\eqref{area-z} from the turning point to the boundary gives the width, and therefore
	\begin{equation}
		\ell=2z_*I_q(z_*),\qquad
		\text{where}\quad I_q(z_*)=\int_0^1\frac{v^2\,\mathrm d v}
		{\sqrt{1-v^4}\sqrt{f_q(z_*v)}}\ .
		\label{rt-width}
	\end{equation}
	Here we have defined $v=z/z_*$ and the cutoff has been taken to zero. Finally the $c$-function is
	\begin{equation}
		\bar C_{\mathrm{RT}}=\beta\frac{\ell^2}{z_*^2}=4\beta I_q(z_*)^2\ .
		\label{rt-cfunction}
	\end{equation}
	This only requires the form \eqref{planar-r} of the metric and holds for any metric function with $f_q$ replaced by $f$. For the neutral background, and for the charged background when $\lambda_{23}=0$ (see Sec.~\ref{sec:onshell}), this is also the $c$-function of a solution of the full theory.

\begin{figure}[h]
		\centering
		\hspace{1cm}\includegraphics[width=0.7\textwidth,keepaspectratio]{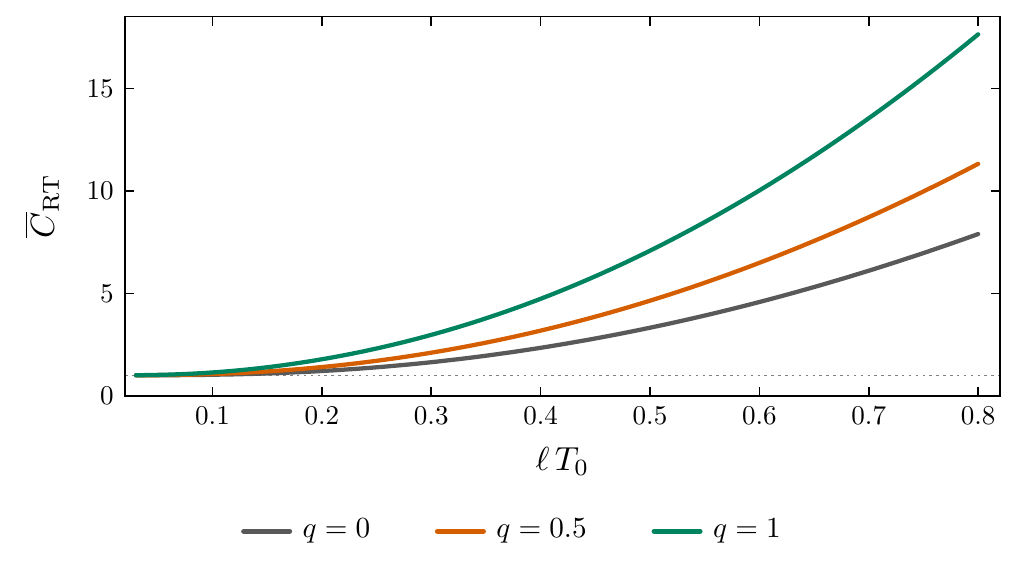}
		\caption{Thermal strip $c$-function of RT surfaces without a cutoff, with $L=z_h=1$, $T_0=(3-q)/(4\pi)$, and $q=0$, $0.5$ and $1$. The increase with width follows from Eq.~\eqref{monotonic-proof}.}
		\label{fig:cfunction}
	\end{figure}

	We now show that $\bar C_{\mathrm{RT}}$ increases with the width $l$ whenever $f'(r)>0$ outside the horizon (equivalently $f'(z)<0)$. Since $\bar C_{\mathrm{RT}}=4\beta I_q^2$ and $\ell=2z_*I_q$, we need only show that $I_q$ increases with $z_*$. For the charged family, with $0<z<z_h$ and $0\le q<3$,
	\begin{equation}
		f_{q,z}(z)=\frac{z^2}{z_h^3}\left(-3(1+q)+4q\frac z{z_h}\right)<0\ ,
		\label{f-negative}
	\end{equation}
	since the bracket is largest at $z=z_h$, where it equals $-(3-q)$.
	Therefore
	\begin{equation}
		I_q'(z_*)=-\frac12\int_0^1
		\frac{v^3 f_{q,z}(z_*v)\,\mathrm d v}{\sqrt{1-v^4}\,f_q(z_*v)^{3/2}}>0\ ,
		\label{monotonic-proof}
	\end{equation}
	so $\bar C_{\mathrm{RT}}=4\beta I_q^2$ increases with $\ell$. The same argument applies to any metric of the form \eqref{planar-r} with $f>0$ and $f'(z)<0$ outside the horizon, which we use in Sec.~\ref{sec:limits-monotonic}. For the charged family the limits are
	\begin{equation}
		\bar C_{\mathrm{RT}}\longrightarrow1\quad(\ell/z_h\longrightarrow0),
		\qquad
		\bar C_{\mathrm{RT}}\sim\beta(\ell/z_h)^2\quad(\ell/z_h\longrightarrow\infty)\ .
	\end{equation}
	At small widths the RT surface remains close to the boundary where the metric is approximately pure AdS, and the entropy is that of the vacuum, so $\bar C_{\mathrm{RT}}\rightarrow1$. At large width the RT surface runs along the horizon so the entropy becomes extensive ($S\simeq L_y\ell\,s_{\rm th}$) and the growth of $\bar C$ comes from thermal entropy. This is the inverted behaviour of $c$-functions in thermal states found in \cite{cartwright2022}. Figure~\ref{fig:cfunction} shows the result without a cutoff, with different charges compared at the same $\ell T_0$.

	\subsection{First-order correction on a fixed background}
	\label{sec:fixed-first-order}
	We now compute the first-order correction to $\bar C$ for the Dong-Camps surfaces of Sec.~\ref{sec:surfaces}, with the charged background held fixed.
	We write the entropy without the Euler term in terms of the dimensionless density $\overline{\mathcal L}=\mathcal L/(\alpha L^2)$,
	\begin{equation}
		\mathcal S\equiv\frac{S_{\mathrm D}-8\pi\lambda_3\mathcal I_E}{\alpha L^2L_y}=\int_{-\ell/2}^{\ell/2}\overline{\mathcal L}\,\mathrm d x\ .
		\label{Jdef}
	\end{equation}
	The first-order correction to $\mathcal S$ can be computed on the unperturbed surface \cite{bueno2021}. Since $\overline{\mathcal L}$ is linear in $g_{23}$, the corrected and area functionals differ on $z_0$ by exactly $g_{23}\mathcal S_1$, where $\mathcal S_1$ is the integral over $x$ of $\partial\overline{\mathcal L}/\partial g_{23}$, evaluated on $z_0$. The first variation of the area term $\mathcal S_0$ vanishes on $z_0$ for fixed endpoints, so moving the surface from $z_0$ to $z_{\mathrm D}$ changes $\mathcal S$ only at second order. Therefore
	\begin{align}
		\mathcal S_{\mathrm D}[z_0]-\mathcal S_0[z_0]&=g_{23}\mathcal S_1=O(g_{23})\ ,\nonumber\\
		\mathcal S_{\mathrm D}[z_{\mathrm D}]-\mathcal S_{\mathrm D}[z_0]&=O(g_{23}^2)\ .
	\end{align}
	The second line is the decrease in entropy obtained by moving the surface to the extremum of the corrected functional. It is not the full higher-curvature correction. In these comparisons the area result uses the same overall factor $\alpha$. If the Einstein normalization $\alpha_0$ is used instead, the area term acquires an additional coupling-dependent rescaling. Adding the two lines gives
	\begin{equation}
		\mathcal S_{\mathrm D}[z_{\mathrm D}]=\mathcal S_0[z_0]+g_{23}\mathcal S_1[z_0]+O(g_{23}^2),\qquad\text{where}\quad 
		\mathcal S_1=-\frac{4qz_*^3}{z_h^4}\int_0^1
		\frac{v^6\,\mathrm d v}{\sqrt{1-v^4}\sqrt{f_q(z_*v)}}\ .
		\label{explicit-J1}
	\end{equation}
	Only the Ricci term contributes to $\mathcal S_1$, because $K=0$ on $z_0$. Using the second equation of Eq.~\eqref{area-z} to write $\mathrm d x=\mathrm d z/z'$, the integral over $x$ becomes one over $v=z/z_*$, with the cutoff taken to zero.
	
	Since $\bar C=\beta\ell^2\,\mathrm d\mathcal S/\mathrm d\ell$ by Eq.~\eqref{Jdef} (the Euler term does not depend on the width), the first-order correction to the normalized $c$-function is 
	\begin{equation}
		\mathcal C_1(\ell,q)
		=\beta\ell^2\frac{\mathrm d\mathcal S_1}{\mathrm d\ell}
		=\beta\ell^2\frac{\mathrm d\mathcal S_1/\mathrm d z_*}{\mathrm d\ell/\mathrm d z_*}\ ,
		\label{c-first-order}
	\end{equation}
	where $\mathcal S_1$ and $\ell$ are functions of $z_*$ along the family of RT surfaces. The full $c$-function is
	\begin{equation}
		\bar C=\bar C_{\mathrm{RT}}+g_{23}\,\mathcal C_1+O(g_{23}^2)\ .
	\end{equation}
	At $\ell T_0=0.30$ and $q=0.5$ for example, we have that $\mathcal C_1=-1.492$. For negative $g_{23}$, a negative $\mathcal C_1$ corresponds to a positive correction to $\bar C$. On the fixed background, $\mathcal C_1$ contains only the change of the entropy functional. In Sec.~\ref{sec:onshell} we include the change of the charged solution at the same order, and in Sec.~\ref{sec:frame-compare} we compare the result with $\mathcal C_1$.
	
	\section{Corrected solution in the Einstein frame}
	\label{sec:onshell}
	In the preceding sections we held the charged background fixed. In this case, the only change in the entropy comes from the curvature-squared terms in the Dong-Camps functional. This is one of two contributions to the entropy, the other being the change in the geometry that a fixed-background calculation leaves out. For an uncharged black brane the geometry does not change, because Einstein metrics also solve the four-dimensional quadratic theory, so in that case the fixed-background result is exact. The charged background however does not solve the field equations of Eq.~\eqref{action} at first order in the quadratic couplings, so the results are not actually those of a state of the quadratic theory. Such calculations on a fixed background can lead to incorrect predictions for qualitative features of the entanglement entropy (in addition to quantitative differences).
	
	Solving the full fourth-order field equations is difficult and no charged solution is known in closed form. In this section we therefore work to first order in the coupling $a$ while also considering the resulting change in the metric, which we now require to be a solution to the field equations at the same order\footnote{Going beyond first order is not consistent with treating Eq.~\eqref{action} as an effective theory, because the cubic curvature terms that have been ignored in the action Eq.~\eqref{action} have couplings of the same order as the second-order effects of the quadratic terms. The same is true of the entropy, since the cubic terms would add their own terms of order $a^2$ to the entropy functional.}. To simplify the analysis we will use a redefinition of the metric which maps the quadratic theory to Einstein gravity coupled to a modified Maxwell theory. Exact redefinitions of this kind for $f(R,R_{\mu\nu})$ theories were used in \cite{mohammadimozaffar2016}. Here we include the Maxwell field and show that the Ricci-squared term can be turned into a quartic Maxwell interaction. In the new variables the action contains no curvature-squared terms so the Dong-Camps functional reduces to the area functional.
	
	First, since the Euler term is topological in four dimensions we can set $\lambda_3=0$. The Maxwell stress tensor is traceless in four dimensions, so the charged background has constant curvature $R_0=4\Lambda_0$, and on such metrics the field equation of the $R^2$ term is proportional to the traceless part of the Einstein equation. Its only effect is to change the Newton constant to $G_{\rm eff}$, with $1/(16\pi G_{\rm eff})=1/(16\pi G)+2\lambda_{13}R_0$ \cite{moon2011}, and one can check that $1/(4G_{\rm eff})=\alpha$. In fact, for $\lambda_{23}=0$ the charged solution with constant curvature solves the field equations exactly once $G$ is replaced by $G_{\rm eff}$ and the Maxwell charge is modified accordingly, and its entropy is $\alpha$ times the area plus the Euler term. Since $\alpha$ is fixed by $C_T$ (Sec.~\ref{sec:cfunction-area}), at fixed $C_T$ the coupling $\lambda_{13}$ has no effect on the entanglement entropy. At first order the effects of the different couplings add independently, so we also set $\lambda_{13}=0$ without loss of generality. The action then becomes
	\begin{equation}
		I=\int\mathrm d^4x\sqrt{-g}\left(\frac{R-2\Lambda_0+aL^2R_{\mu\nu}R^{\mu\nu}}{16\pi G}-\frac14F_{\mu\nu}F^{\mu\nu}\right),
		\qquad a\equiv\frac{16\pi G\lambda_{23}}{L^2}\ ,
		\label{action-a}
	\end{equation}
	where $a$ is a dimensionless coupling related to $g_{23}$ by $g_{23}=a/(1-6a)$.
	
	\subsection{Field redefinition}
	We will show that at first order in $a$, the theory \eqref{action-a} is equivalent to Einstein--Maxwell theory with a different Newton constant and an additional quartic term for the Maxwell field after a redefinition of the metric. The Ricci-squared term in the action can be written
	\begin{equation}
		R_{\mu\nu}R^{\mu\nu}=2\Lambda_0(R-2\Lambda_0)+(R_{\mu\nu}-\Lambda_0g_{\mu\nu})(R^{\mu\nu}-\Lambda_0g^{\mu\nu})\ ,
		\label{frame-split}
	\end{equation}
	Since $\Lambda_0L^2=-3$, the first term changes the coefficient of $R-2\Lambda_0$ in Eq.~\eqref{action-a} from $1$ to $1-6a$. This is the same as replacing $G$ by
	\begin{equation}
		G_{\rm eff}=\frac{G}{1-6a}\ ,\qquad \frac{1}{4G_{\rm eff}}=\alpha\ ,
		\label{geff}
	\end{equation}
	where $\alpha=\alpha_0(1-6a)$ is the coefficient of the area term found in Sec.~\ref{sec:surfaces}.
	
	The second term of Eq.~\eqref{frame-split} is quadratic in $R_{\mu\nu}-\Lambda_0g_{\mu\nu}$. At zeroth order the field equations are $G_{\mu\nu}+\Lambda_0g_{\mu\nu}=8\pi G\,T_{\mu\nu}$, where $T_{\mu\nu}$ is the Maxwell stress tensor and is traceless. As a result the trace of the zeroth-order equation gives $R=4\Lambda_0$, and therefore $R_{\mu\nu}-\Lambda_0g_{\mu\nu}=8\pi G\,T_{\mu\nu}$ on zeroth-order solutions. Adding and subtracting $8\pi G\,T_{\mu\nu}$, we write $R_{\mu\nu}-\Lambda_0g_{\mu\nu}=8\pi G\,T_{\mu\nu}+(R_{\mu\nu}-\Lambda_0g_{\mu\nu}-8\pi G\,T_{\mu\nu})$, where the term in brackets is the zeroth-order field equation and vanishes on-shell. Inserting this into $(R_{\mu\nu}-\Lambda_0g_{\mu\nu})(R^{\mu\nu}-\Lambda_0g^{\mu\nu})$  of Eq.~\eqref{frame-split} and multiplying it out gives
	\begin{equation}
		R_{\mu\nu}R^{\mu\nu}=2\Lambda_0(R-2\Lambda_0)+(8\pi G)^2\,T_{\mu\nu}T^{\mu\nu}
		+16\pi G\,T^{\mu\nu}\big(G_{\mu\nu}+\Lambda_0g_{\mu\nu}-8\pi G\,T_{\mu\nu}\big)
		+\ldots\ 
		\label{frame-expansion}
	\end{equation}
	where we have used $T^{\mu\nu}g_{\mu\nu}=0$ to replace $R_{\mu\nu}$ by $G_{\mu\nu}$, and the omitted terms are quadratic in the zeroth-order field equations. Such terms have a variation that vanishes on zeroth-order solution and do not change the first-order solution or the entropy (at first order). 
	
	The last term in Eq.~\eqref{frame-expansion} is linear in the field equations and can be removed by a redefinition of the metric. To see this, we first compute how the Einstein--Maxwell action
	\begin{equation}
		I_{\rm EM}[g]=\int\mathrm d^4x\sqrt{-g}\left(\frac{R-2\Lambda_0}{16\pi G}-\frac14F_{\mu\nu}F^{\mu\nu}\right)
	\end{equation}
	changes under a small change of the metric, $g_{\mu\nu}\to g_{\mu\nu}+\delta g_{\mu\nu}$. $F_{\mu\nu}$ does not depend on the metric so does not change. The inverse metric changes by $\delta g^{\mu\nu}=-g^{\mu\alpha}g^{\nu\beta}\delta g_{\alpha\beta}$, and the determinant by $\delta\sqrt{-g}=\tfrac12\sqrt{-g}\,g^{\mu\nu}\delta g_{\mu\nu}$. Using the standard result for gravitational terms and computing the change in the Maxwell term, the action changes (up to a boundary term) as
	\begin{equation}
		I_{\rm EM}[g+\delta g]-I_{\rm EM}[g]=-\frac1{16\pi G}\int\mathrm d^4x\sqrt{-g}\,\big(G^{\mu\nu}+\Lambda_0g^{\mu\nu}-8\pi G\,T^{\mu\nu}\big)\,\delta g_{\mu\nu}+O(\delta g^2)\ .
		\label{EM-variation}
	\end{equation}
	A change in the metric therefore changes the Einstein--Maxwell action by a term that is linear in the zeroth-order field equations and has the same form as the last term of Eq.~\eqref{frame-expansion}.
	
	We now write the full action \eqref{action-a} using Eq.~\eqref{frame-expansion}, giving
	\begin{align}
		I[g]=I_{\rm EM}[g]+\frac{aL^2}{16\pi G}\int\mathrm d^4x&\sqrt{-g}\,\Big(2\Lambda_0(R-2\Lambda_0)+(8\pi G)^2T_{\mu\nu}T^{\mu\nu}\nonumber\\
		&+16\pi G\,T_{\mu\nu}\big(G^{\mu\nu}+\Lambda_0g^{\mu\nu}-8\pi G\,T^{\mu\nu}\big)+\ldots\Big)\ .
		\label{action-expanded}
	\end{align}
	The last term is the one to be removed by redefining $g$. Comparing Eq.~\eqref{EM-variation} to Eq.~\eqref{action-expanded}, this requires $aL^2T_{\mu\nu}=\delta g_{\mu\nu}/16\pi G$. Therefore we have 
	\begin{equation}
		\delta g_{\mu\nu}=g_{\mu\nu}-\tilde g_{\mu\nu}=16\pi G\,aL^2\,T_{\mu\nu}\ .
		\label{frame-redefinition}
	\end{equation}
	With this choice, rewriting $I_{\rm EM}[g]$ in terms of $\tilde g_{\mu\nu}$ produces, by Eq.~\eqref{EM-variation}, a term that cancels the last term of Eq.~\eqref{action-expanded}. The remaining terms of order $a$ change only at order $a^2$ when $g_{\mu\nu}$ is replaced by $\tilde g_{\mu\nu}$, so that
	\begin{equation}
		I=I_{\rm EM}[\tilde g]+\frac{aL^2}{16\pi G}\int\mathrm d^4x\sqrt{-\tilde g}\,\Big(2\Lambda_0(\tilde R-2\Lambda_0)+(8\pi G)^2T_{\mu\nu}T^{\mu\nu}\Big)+O(a^2)\ .
	\end{equation}
	where $\tilde R$ is the scalar curvature of $\tilde g_{\mu\nu}$, and indices are now raised with $\tilde g^{\mu\nu}$. By Eq.~\eqref{geff}, the term $2\Lambda_0(\tilde R-2\Lambda_0)$ combines with the Einstein--Hilbert term of $I_{\rm EM}[\tilde g]$ to replace $G$ by $G_{\rm eff}$, and $aL^2(8\pi G)^2/(16\pi G)=4\pi G\,aL^2$, so in terms of $\tilde g_{\mu\nu}$ the action is finally
	\begin{equation}
		I=\int\mathrm d^4x\sqrt{-\tilde g}\left(\frac{\tilde R-2\Lambda_0}{16\pi G_{\rm eff}}-\frac14F_{\mu\nu}F^{\mu\nu}+4\pi G\,aL^2\,T_{\mu\nu}T^{\mu\nu}\right)+O(a^2)\ .
		\label{einstein-frame-action}
	\end{equation}
	At first order, quadratic gravity with a Maxwell field is therefore just Einstein--Maxwell theory with Newton constant $G_{\rm eff}$ and a quartic interaction of the gauge field, which has the form of the leading correction appearing in Born--Infeld theory.

	The shift in Eq.~\eqref{frame-redefinition} is proportional to the Maxwell stress tensor. It is regular at the horizon, and near the boundary it falls off as $z^4$ relative to the metric, faster than the terms of order $z^3$ that determine the energy density. The temperature, the charge density, the energy and entropy densities, and the width of a boundary region are therefore the same in both frames. The matter terms in Eq.~\eqref{einstein-frame-action} do not contain the curvature, so in the Einstein frame the Dong-Camps functional reduces to the area functional divided by $4G_{\rm eff}$ (i.e. $\alpha$ times the area). The entropy of a boundary region $A$ is therefore
	\begin{equation}
		S_A=\alpha\,{\rm Area}_{\tilde g}\big(\tilde\Sigma_A\big)+O(a^2)\ ,
		\label{frame-entropy}
	\end{equation}
	where $\tilde\Sigma_A$ is the RT surface of $A$ in the Einstein-frame metric, in agreement with the general argument of \cite{mohammadimozaffar2016}. In particular, at first order the Dong-Camps surfaces of Sec.~\ref{sec:surfaces} are the area-extremal surfaces of $g_{\mu\nu}-16\pi G\,aL^2T_{\mu\nu}$, and their displacement from the RT surfaces comes from the difference between the radial and transverse components of the Maxwell stress tensor. This also reproduces, at first order, the classification of Sec.~\ref{sec:rigidity} for backgrounds that solve the field equations. The surfaces do not move on the neutral brane, where $T_{\mu\nu}=0$, and $\lambda_{13}$ never moves them, since it only changes $G$.
	
	\subsection{Charged solution and thermodynamics}
	Working in the Einstein frame allows us to find static, planar, charged solutions directly. We consider an ansatz with a single metric function $\tilde f(z)$ in the Einstein frame,
	\begin{equation}
		\mathrm d\tilde s^2=\frac{L^2}{z^2}\left(-\tilde f(z)\,\mathrm d t^2+\frac{\mathrm d z^2}{\tilde f(z)}+\mathrm d x^2+\mathrm d y^2\right),
		\qquad A_\mu\mathrm d x^\mu=\phi(z)\,\mathrm d t\ ,
		\label{frame-ansatz}
	\end{equation}
	and use the fact that the $tt$ and $zz$ components of the matter stress tensor are equal for a purely electric field. In the original $g_{\mu\nu}$ frame a second metric function would be needed to solve \eqref{action}.
	
	We solve the Maxwell and Einstein equations of Eq.~\eqref{einstein-frame-action} for this ansatz to first order in $a$ in Appendix~\ref{app:bulk}. For a charge density $\rho$, the gauge field is
	\begin{equation}
		\phi'=-\rho\left(1-4aq\,u^4\right),\qquad
		q=\frac{4\pi G_{\rm eff}\,\rho^2z_h^4}{L^2}\ ,\qquad u=\frac{z}{z_h}\ ,
		\label{frame-gauge}
	\end{equation}
	where a prime means $\mathrm d/\mathrm d z$ and $z_h$ is the location of the horizon. At $a=0$ this $q$ is the charge parameter of Eq.~\eqref{rn-z}, and the difference between $G$ and $G_{\rm eff}$ in the order-$a$ term is of order $a^2$. The metric function is
	\begin{equation}
		\tilde f(z)=1-\left(1+q-\frac25aq^2\right)u^3+qu^4-\frac25aq^2u^8\ ,
		\label{einstein-frame-metric}
	\end{equation}
	which reduces to $f_q$ of Eq.~\eqref{rn-z} at $a=0$. Apart from the horizon condition, the coupling enters only through the term of order $u^8$.

	The thermodynamic quantities follow directly. The temperature is $T=-\tilde f'(z_h)/(4\pi)$, and $z_h\tilde f'(z_h)=-3(1+q-\tfrac25aq^2)+4q-\tfrac{16}5aq^2=-(3-q+2aq^2)$. The entropy density is $\alpha$ times the horizon area per unit boundary area, $L^2/z_h^2$. As in Einstein gravity, the energy density is set by the coefficient of $z^3$ in $\tilde f$, since the term of order $z^8$ falls off too quickly to contribute. The chemical potential is $\mu=\phi(0)-\phi(z_h)=-\int_0^{z_h}\phi'\,\mathrm d z$. Altogether we have that
	\begin{align}
		T&=\frac{3-q+2aq^2}{4\pi z_h}\ , & s&=\frac{\alpha L^2}{z_h^2}\ ,\nonumber\\
		\mathcal E&=\frac{\alpha L^2}{2\pi z_h^3}\left(1+q-\frac25aq^2\right)\ , &
		\mu&=\rho z_h\left(1-\frac45aq\right)\ .
		\label{frame-thermo}
	\end{align}
	One can check that these satisfy the first law $\mathrm d\mathcal E=T\mathrm d s+\mu\,\mathrm d\rho$ at first order and the relation $\mathcal E=\tfrac23(Ts+\mu\rho)$ as required by scale invariance. 
	
	\subsection{Comparison at fixed \texorpdfstring{$C_T$}{CT} and ensemble choice}
	To see the effect of the Ricci-squared coupling $a$ on a state, we want to compare the $a$-corrected theory with Einstein--Maxwell theory with the same $C_T$ (i.e. the same $\alpha$) and the same Maxwell term. This is the same normalization used for $\bar C$ in Sec.~\ref{sec:cfunction-area}, where dividing by $\alpha L^2$ is equivalent to dividing by $C_T$. The reference solution is Eq.~\eqref{einstein-frame-metric} with $a=0$. If we were to compare with the Einstein--Maxwell theory with $G$, this would correspond to a different value of $C_T$ and, since $q\propto G\rho^2$, a different amount of charge per degree of freedom at a given $\rho$.\footnote{This adds $6\,\partial\bar C_{\mathrm{RT}}/\partial\ln G$ at fixed $(T,\rho,\ell)$ to the first-order coefficient $\mathcal C$ of Sec.~\ref{sec:frame-entanglement}, because $G_{\rm eff}=G(1+6a)$ at first order. At $q=0.5$ and $\ell T_0=0.30$ it changes $\mathcal C_{T,\rho}=-0.315$ to $+1.731$.} As discussed at the start of this section, the $R^2$ coupling then has no effect on the entanglement entropy.
	
	A state is specified by two thermodynamic variables, and we will show that the sign of the correction depends on which two are held fixed. We consider separately fixing the energy and charge density $(\mathcal E,\rho)$, the temperature and charge density $(T,\rho)$, and the temperature and chemical potential $(T,\mu)$. In the first two cases fixing $\rho$ fixes $q/z_h^4=4\pi G_{\rm eff}\rho^2/L^2$ (which is the coefficient of $z^4$ in $\tilde f$) but requires a change in $z_h$ and $q$. We write $\delta z_h$ for the first-order shift of the horizon. Since $q/z_h^4$ is fixed, $q$ then changes by $\delta q/q=4\,\delta z_h/z_h$, so we only need to find $\delta z_h$. We will also write the corrected metric function as
	\begin{equation}
		\tilde f=f_q+a\,p(u)+O(a^2)\ ,
	\end{equation}
	where $f_q$ is the reference solution with the same values of the fixed quantities, and $u=z/z_h$ is defined with the horizon of the reference solution.
	
	At fixed $(\mathcal E,\rho)$, the coefficient of $z^3$ in $\tilde f$ is $-(1+q-\tfrac25aq^2)/z_h^3=-2\pi\mathcal E/(\alpha L^2)$ by Eq.~\eqref{frame-thermo}, so, like the coefficient of $z^4$, it does not change. The only change is the last term of Eq.~\eqref{einstein-frame-metric}. The horizon moves because now $\tilde f(z_h+\delta z_h)$ must vanish by definition. With the coefficients of $z^3$ and $z^4$ held fixed this requires $f_{q,z}(z_h)\,\delta z_h-\tfrac25aq^2=0$, and $f_{q,z}(z_h)=-(3-q)/z_h$ by Eq.~\eqref{f-negative}. Therefore
	\begin{equation}
		p_{\mathcal E,\rho}(u)=-\frac25\,q^2u^8\ ,\qquad
		\frac{\delta z_h}{z_h}\bigg|_{\mathcal E,\rho}=-\frac{2aq^2}{5(3-q)}\ .
	\end{equation}
	
	At fixed $(T,\rho)$ the horizon now has to move to keep the temperature fixed. At $a=0$ the temperature is $(3-q)/(4\pi z_h)$. With $q/z_h^4$ fixed its derivative with respect to $z_h$ is $-3(1+q)/(4\pi z_h^2)$, so by Eq.~\eqref{frame-thermo} keeping $T$ fixed requires
	\begin{equation}
		-\frac{3(1+q)}{4\pi z_h^2}\,\delta z_h+\frac{2aq^2}{4\pi z_h}=0\ ,\qquad\text{so}\qquad
		\frac{\delta z_h}{z_h}\bigg|_{T,\rho}=\frac{2aq^2}{3(1+q)}\ .
	\end{equation}
	The resulting change in the metric function is then
	\begin{equation}
		p_{T,\rho}(u)=q^2u^3\left(\frac{4(9-q)}{15(1+q)}-\frac25\,u^5\right)\ .
		\label{p-temperature}
	\end{equation}
	The term in brackets decreases with $u$ and equals $2(3-q)/3(1+q)$ at $u=1$, which is positive for $q<3$. Hence
	\begin{equation}
		p_{\mathcal E,\rho}(u)<0\ ,\qquad p_{T,\rho}(u)>0\qquad(0<u\le1,\quad0<q<3)\ .
		\label{p-signs}
	\end{equation}
	
	At fixed $(T,\mu)$ the charge density is not fixed, so $q$ and $z_h$ change independently. Since $q\propto\rho^2z_h^4$, Eq.~\eqref{frame-thermo} gives $\mu\propto\sqrt q\,(1-\tfrac45aq)/z_h$, and to first order
	\begin{equation}
		\frac{\delta\mu}{\mu}=\frac12\frac{\delta q}{q}-\frac{\delta z_h}{z_h}-\frac45aq\ ,\qquad
		\frac{\delta T}{T}=-\frac{\delta z_h}{z_h}+\frac{-\delta q+2aq^2}{3-q}\ .
	\end{equation}
	Setting both to zero gives
	\begin{equation}
		\frac{\delta z_h}{z_h}\bigg|_{T,\mu}=\frac{2aq^2}{5(3+q)}\ ,\qquad
		\frac{\delta q}{q}\bigg|_{T,\mu}=\frac{8aq}{5}+\frac{4aq^2}{5(3+q)}\ .
	\end{equation}
	Now both the coefficient of $z^3$, $(1+q-\tfrac25aq^2)/z_h^3$, and the coefficient of $z^4$, $q/z_h^4$, change. The net result is that
	\begin{equation}
		p_{T,\mu}(u)=q^2\left(-\frac45\,u^3+\frac45\,\frac{6+q}{3+q}\,u^4-\frac25\,u^8\right)\ ,
		\label{p-chemical}
	\end{equation}
	which is negative near the boundary and equals $2q^2(3-q)/5(3+q)>0$ at $u=1$, so unlike the other two it changes sign between the boundary and the horizon.
	The correction to the thermal entropy behaves the same way. Since $s=\alpha L^2/z_h^2$ with $\alpha$ fixed, $\partial_a\ln s=-2\,\delta z_h/(az_h)$, and therefore
	\begin{equation}
		\frac{\partial\ln s}{\partial a}\bigg|_{\mathcal E,\rho}=\frac{4q^2}{5(3-q)}\ ,\qquad
		\frac{\partial\ln s}{\partial a}\bigg|_{T,\rho}=-\frac{4q^2}{3(1+q)}\ ,\qquad
		\frac{\partial\ln s}{\partial a}\bigg|_{T,\mu}=-\frac{4q^2}{5(3+q)}\ .
		\label{entropy-shifts}
	\end{equation}
	For $a>0$ the thermal entropy density increases at fixed energy and charge densities, and decreases at fixed temperature and charge density or at fixed temperature and chemical potential. At fixed $(T,\mu)$ the energy density instead increases, since the change of the coefficient of $z^3$ gives $\partial_a\ln\mathcal E|_{T,\mu}=4q^2/5(1+q)>0$.
	
	\subsection{Entanglement entropy and $c$-function}
	\label{sec:frame-entanglement}
	We now compute the correction to the entanglement entropy (in three ensembles) and to the $c$-function, measured relative to the reference solution. First, the entanglement entropy can be treated quite generally. From Eq.~\eqref{frame-entropy}, the first-order change of the entanglement entropy of any boundary region $A$, not just the strip, follows from the change of the Einstein-frame metric. Suppose $\Sigma$ is the RT surface of $A$ in the `reference' solution, with induced metric $h_{ij}$. Since $\Sigma$ is extremal, its displacement does not change the area at first order, and only the change of $\tilde g_{\mu\nu}$ on $\Sigma$ contributes to the change in $S_A$. In the gauge of Eq.~\eqref{frame-ansatz} the components $\tilde g_{xx}$ and $\tilde g_{yy}$ do not change and a static surface has no $\tilde g_{tt}$ component in the induced metric. The only contribution to the change in  $S_A$ comes from the $\tilde g_{zz}$ component which equals $L^2/(z^2\tilde f)$. The induced metric changes by $\partial_a\tilde g_{zz}\,\partial_iz\,\partial_jz$, where  $\partial_a\tilde g_{zz}=-L^2p/(z^2f_q^2)$. Then using $\delta\sqrt h=\tfrac12\sqrt h\,h^{ij}\delta h_{ij}$ we have
	\begin{equation}
		\frac{\partial S_A}{\partial a}=-\frac{\alpha L^2}{2}\int_\Sigma\mathrm d^2x\,\sqrt h\;h^{ij}\partial_iz\,\partial_jz\;\frac{p(z/z_h)}{z^2f_q(z)^2}\ .
		\label{general-region-variation}
	\end{equation}
	The integral is finite at the boundary because $p=O(z^3)$, so the result does not depend on the cutoff. Since $h^{ij}\partial_iz\,\partial_jz\ge0$, Eq.~\eqref{p-signs} gives, for the first two ensembles,
	\begin{equation}
		\frac{\partial S_A}{\partial a}\bigg|_{\mathcal E,\rho}>0\ ,\qquad
		\frac{\partial S_A}{\partial a}\bigg|_{T,\rho}<0
	\end{equation}
	for a boundary region of any shape (not just strips). For $a>0$ the entanglement entropy of any region is larger than in Einstein--Maxwell theory with the same $C_T$ at the same energy and charge densities, and smaller at the same temperature and charge density. For large regions this behavior reduces to the changes of the thermal entropy density in Eq.~\eqref{entropy-shifts}. At fixed $(T,\mu)$, $p$ changes sign and Eq.~\eqref{general-region-variation} does not fix the sign of the correction. Small regions, whose surfaces stay where $p<0$, have $\partial_aS_A>0$, while large regions, whose surfaces run along the horizon, have $\partial_aS_A<0$. This all assumes we work to first order in $a$ and that the dominant extremal surface is the one that connects continuously to $\Sigma$.

	We now consider the behaviour of the $c$-function. In the Einstein frame the surfaces are area-extremal, so Eqs.~\eqref{rt-width} and \eqref{rt-cfunction} hold with $f_q$ replaced by $\tilde f$, i.e.
	\begin{equation}
		\bar C=\frac{\beta\ell^2}{z_*^2}\ ,\qquad
		\ell=2z_*\int_0^1\frac{v^2\,\mathrm d v}{\sqrt{1-v^4}\sqrt{\tilde f(z_*v)}}\ ,
	\end{equation}
	where $z_*$ is the turning point. Since $\tilde f=f_q+ap$, differentiating the width at fixed $z_*$ gives
	\begin{equation}
		\frac{\partial\ell}{\partial a}\bigg|_{z_*}=-z_*\int_0^1\frac{v^2\,p(z_*v/z_h)\,\mathrm d v}{\sqrt{1-v^4}\,f_q(z_*v)^{3/2}}\ .
	\end{equation}
	At fixed width the turning point therefore moves by $\partial_az_*=-(\partial\ell/\partial a)/(\partial\ell/\partial z_*)$. Writing $\bar C=\bar C_{\mathrm{RT}}+a\,\mathcal C+O(a^2)$, where $\bar C_{\mathrm{RT}}$ is the result \eqref{rt-cfunction} for the reference solution, we obtain
	\begin{equation}
		\mathcal C=-\frac{2\beta\ell^2}{z_*^3}\,\partial_az_*
		=\frac{2\beta\ell^2}{z_*^3}\,\frac{\partial\ell/\partial a}{\partial\ell/\partial z_*}\ .
		\label{c-physical}
	\end{equation}
	Since $\partial\ell/\partial z_*>0$, $\mathcal C$ has the opposite sign of $p$, therefore $\mathcal C_{\mathcal E,\rho}>0$ and $\mathcal C_{T,\rho}<0$ for any width of boundary region, while $\mathcal C_{T,\mu}$ changes sign with the width. At $q=0.5$ and $\ell T_0=0.30$ for example, where $T_0$ is the temperature of the reference solution, we find $\mathcal C_{\mathcal E,\rho}=0.037$, $\mathcal C_{T,\rho}=-0.315$ and $\mathcal C_{T,\mu}=-0.062$. The three coefficients are shown in Fig.~\ref{fig:ensembles}.
	
	The limits of small and large width relate these coefficients to the thermodynamics. At small width we expand Eq.~\eqref{rt-cfunction} for a metric function $1-c_3(z/z_h)^3+O(z^4)$. Using Eq.~\eqref{rt-width} and Eq.~\eqref{beta} we find that
	\begin{equation}
		\bar C=1+\frac{\pi\beta^2}{4}\,c_3\left(\frac{\ell}{z_h}\right)^3+O(\ell^4)\ .
		\label{small-c3}
	\end{equation}
	From Eq.~\eqref{frame-thermo} the coefficient $c_3$ is $2\pi z_h^3\mathcal E/(\alpha L^2)$, so this is the first law of entanglement for the strip,
	\begin{equation}
		\bar C=1+\frac{\pi^2\beta^2}{2}\,\frac{\ell^3\,\mathcal E}{\alpha L^2}+O(\ell^4)\ .
	\end{equation}
	At fixed $(T,\rho)$, Eq.~\eqref{p-temperature} changes $c_3$ by $-4aq^2(9-q)/15(1+q)$, which is the decrease in energy density at fixed temperature and charge density, and so the correction is
\begin{equation}
	\mathcal C_{T,\rho}=-\frac{\pi\beta^2}{4}\,\frac{4q^2(9-q)}{15(1+q)}\left(\frac{\ell}{z_h}\right)^3+O(\ell^6)\ .
\end{equation}
The next correction is of order $\ell^6$ because $p_{T,\rho}$ has no term of order $u^4$. In the same way, Eq.~\eqref{p-chemical} increases $c_3$, so $\mathcal C_{T,\mu}$ is positive at small width, while at fixed $(\mathcal E,\rho)$ the coefficient $c_3$ does not change and the correction only appears at  $\mathcal{O}(\ell/z_h)^8$. At large width the turning point approaches the horizon, which moves to $z_h+\delta z_h$, so $\bar C=\beta\ell^2/z_*^2$ and Eq.~\eqref{entropy-shifts} give
\begin{equation}
	\mathcal C_{\mathcal E,\rho}\simeq\frac{4q^2}{5(3-q)}\,\beta\left(\frac{\ell}{z_h}\right)^2,\qquad
	\mathcal C_{T,\rho}\simeq-\frac{4q^2}{3(1+q)}\,\beta\left(\frac{\ell}{z_h}\right)^2,\qquad
	\mathcal C_{T,\mu}\simeq-\frac{4q^2}{5(3+q)}\,\beta\left(\frac{\ell}{z_h}\right)^2\ .
\end{equation}
At small width the strip therefore measures the change of the energy density, and at large width the change of the thermal entropy density. At fixed $(T,\mu)$ these have opposite signs, so $\mathcal C_{T,\mu}$ is positive at small width and negative at large width. For $q=0.5$ it vanishes around $\ell T_0=0.157$.
	
	\subsection{Comparison to the fixed background}
	\label{sec:frame-compare}
\begin{figure}[h]
		\centering
		\includegraphics[width=1\textwidth]{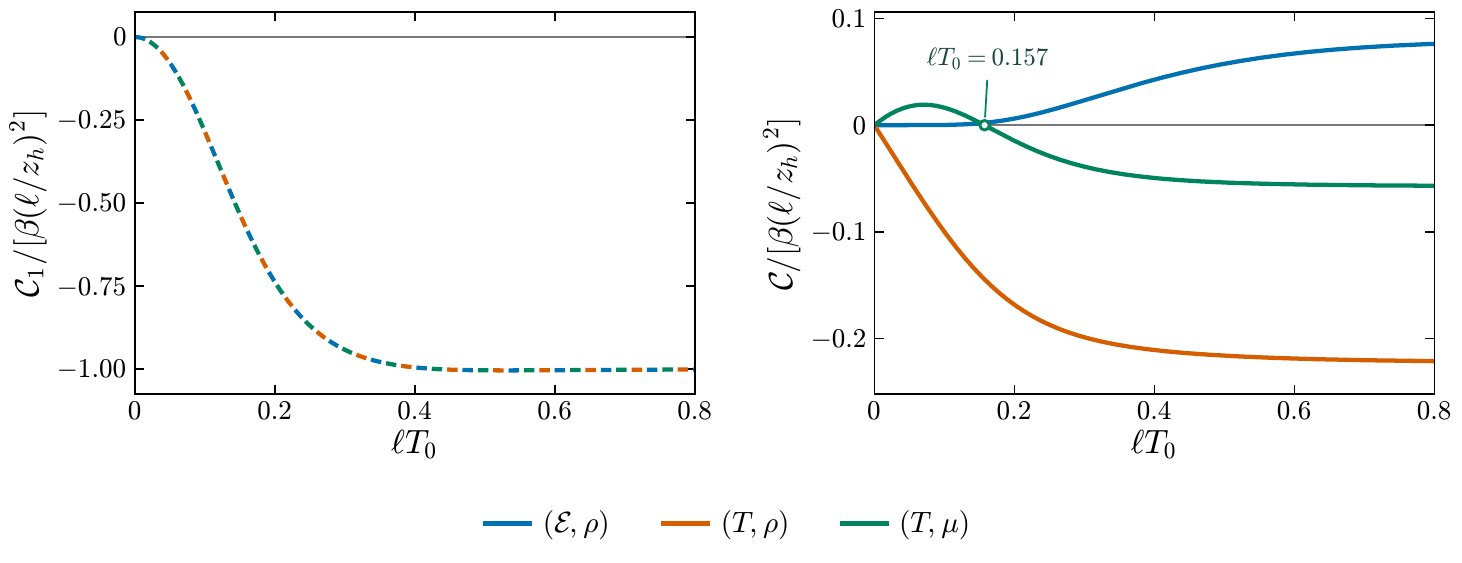}
		\caption{First-order correction to the normalized $c$-function at $q=0.5$, with $L=z_h=1$, divided by $\beta(\ell/z_h)^2$, where $T_0$ is the temperature of the reference solution. (a) The fixed-background coefficient $\mathcal C_1$ of Eq.~\eqref{c-first-order}, which approaches $-2q$ at large width. (b) The coefficient $\mathcal C$ of Eq.~\eqref{c-physical} for the corrected solution compared at fixed $C_T$, holding $(\mathcal E,\rho)$, $(T,\rho)$ or $(T,\mu)$ fixed. At large width each curve approaches the change of the thermal entropy density in Eq.~\eqref{entropy-shifts}. The $(T,\mu)$ curve vanishes at $\ell T_0=0.157$, marked by the dot.}
		\label{fig:ensembles}
	\end{figure}

	On the fixed background $\mathcal C_1$ is negative at every width. In Eq.~\eqref{explicit-J1} both $z_*^3$ and the integral increase with $z_*$, the latter by Eq.~\eqref{f-negative}, so $\mathcal S_1$ decreases with $z_*$. Since $\ell$ increases with $z_*$, Eq.~\eqref{c-first-order} then gives $\mathcal C_1<0$. At small width $f_q\simeq1$ in Eq.~\eqref{explicit-J1}, and the integral there equals $\tfrac35I_q(0)$. At large width the surface runs along the horizon, where $K=0$ and the Ricci term in Eq.~\eqref{factorizedlag} equals $2q$, and since this part of the surface grows with the width we get that
	\begin{equation}
		\frac{\mathrm d\mathcal S}{\mathrm d\ell}\longrightarrow\frac{1-2qg_{23}}{z_h^2}\qquad(\ell/z_h\to\infty)\ .
	\end{equation}
	Using $\bar C=\beta\ell^2\,\mathrm d\mathcal S/\mathrm d\ell$, $z_*\simeq\ell/[2I_q(0)]$ at small width and $4\beta I_q(0)^2=1$, the two limits are
	\begin{equation}
		\mathcal C_1\simeq-\frac{18}{5}\,q\beta^2\left(\frac{\ell}{z_h}\right)^4\quad(\ell/z_h\to0)\ ,\qquad
		\mathcal C_1\simeq-2q\,\beta\left(\frac{\ell}{z_h}\right)^2\quad(\ell/z_h\to\infty)\ .
		\label{c1-limits}
	\end{equation}
	In the Einstein frame, $\mathcal C_1$ is the effect of the redefinition \eqref{frame-redefinition} on the uncorrected solution, without accounting for the change of the solution. Since $g_{23}=a+O(a^2)$, the fixed-background coefficient $\mathcal C_1$ and the coefficient $\mathcal C$ of the corrected solution can be compared directly at first order. In Figure~\ref{fig:ensembles} we compare the two at $q=0.5$. 
	
	On the left, we see that $\mathcal C_1$ is negative at every width and approaches $-2q$ at large width. The corrected coefficients on the right behave differently depending on the chosen ensemble. At fixed $(T,\rho)$ the correction to the $c$-function is negative at every width, like $\mathcal C_1$, but at large width it approaches $-4q^2/3(1+q)$, which at $q=0.5$ is less than a quarter of the fixed-background value. Near $\ell=0$ it also grows linearly, while $\mathcal C_1$ starts flat, because the two begin at different orders in $\ell$ (Eqs.~\eqref{small-c3} and~\eqref{c1-limits}). At fixed $(\mathcal E,\rho)$ the correction is positive at every width, with the opposite sign to $\mathcal C_1$. At fixed $(T,\mu)$ it is positive for small widths and changes sign around $\ell T_0=0.157$. The fixed-background calculation therefore does not determine the size  or the sign of the correction for a state of the quadratic theory, the sign itself depends on which quantities are held fixed.
	
	\subsection{Monotonicity of the corrected \texorpdfstring{$c$}{c}-function}
	\label{sec:limits-monotonic}
	Finally we return to the growth of $\bar C$ with the width. The proof of Sec.~\ref{sec:cfunction-area} uses only that the metric function is positive and decreases towards the horizon, $f'(z)<0$ for $0<z<z_h$. In the Einstein frame the surfaces are area-extremal, so the same proof applies to the corrected solution if $\tilde f'(z)<0$. From Eq.~\eqref{einstein-frame-metric},
	\begin{equation}
		\tilde f'(z)=\frac{u^2}{z_h}\left(-3\left(1+q-\frac25aq^2\right)+4qu-\frac{16}{5}\,aq^2u^5\right)\ .
	\end{equation}
	The derivative of the bracket with respect to $u$ is $4q(1-4aqu^4)$, which is positive for $0<u<1$ if $4aq<1$. At $u=1$ the bracket equals $-(3-q+2aq^2)=-4\pi z_hT<0$. If $4aq<1$, the bracket is therefore negative for $0<u<1$, so $\tilde f'(z)<0$, and since $\tilde f(z_h)=0$ this also gives $\tilde f>0$ outside the horizon. From Eq.~\eqref{monotonic-proof}, $\bar C$ then increases as the width increases, and this holds whichever variables are held fixed. The condition $4aq<1$ is satisfied for every $a<0$, and for $0\le q<3$ it is satisfied whenever $a<1/12$. Within the range where the first-order solution is valid, the higher-curvature terms therefore change how fast $\bar C$ grows with the width but cannot reverse the growth, and the $c$-function remains monotonic.

	\section{Conclusions}
	\label{sec:conclusions}
	In this work, we considered how curvature-squared corrections to Einstein gravity change the holographic entanglement entropy of a strip in a three-dimensional boundary theory. This can occur through the entropy functional itself, the surface on which it is evaluated, and through the bulk geometry. In four bulk dimensions the corrections reduce to two couplings that can affect the shape of the extremal surface, $\lambda_{13}$ and $\lambda_{23}$, together with an Euler term that only adds a topological constant. For planar geometries described by a single metric function, we derived constraints on the background required for RT surfaces to also extremize the Dong-Camps functional. When $\lambda_{23}\neq0$ only the neutral black brane satisfies them, and when $\lambda_{23}=0$ the requirement is constant scalar curvature, which allows a charge term of Reissner-Nordstr\"om form. Since the extremal surface bounds the region of the bulk that is encoded in the reduced state of the strip, this classification has a simple boundary interpretation. In a neutral thermal state the corrections only change the overall coefficient $\alpha$, which is fixed by $C_T$, while the associated bulk region stays the same, whereas a finite charge density makes the bulk curvature depend on direction and is enough to move the surface. In the Einstein frame of Section~\ref{sec:onshell} this displacement comes from the difference between the radial and transverse components of the Maxwell stress tensor.
	
	On a fixed charged background we found the first-order displacement of the corrected surfaces from a linear equation, and checked it against nonlinear solutions of the full fourth-order equation (Appendix~\ref{app:nonlinear}). The displacement is largest near the edges of the strip and smaller at the turning point. Because the original surface already extremizes the leading entropy, moving it changes the entropy only at second order in the coupling. The first-order correction to the entanglement entropy is therefore determined entirely by the change of the functional on the unperturbed surface. On a fixed background, the corrections thus mainly reweight the contributions of the different parts of a nearly unchanged surface.
	
	We then used the width derivative of the entropy to define a thermal strip $c$-function, normalized by $\alpha L^2$. In this theory the strip coefficient and $C_T$ are rescaled by the same factor, so this normalization measures entanglement in units of the number of degrees of freedom seen by the stress tensor. We proved that $\bar C$ increases with width for RT surfaces in any planar metric whose metric function decreases towards the horizon, which includes the charged family. In a thermal state this growth reflects the crossover from vacuum entanglement at short distances (which counts degrees of freedom) to the extensive thermal entropy at distances larger than the inverse temperature, and is a property of the state distinct from the monotonicity of vacuum renormalization-group flows. Since the first-order corrected solution also has this property, the higher-curvature terms leave this crossover qualitatively unchanged.
	
	The quadratic terms also change the charged solution itself at the same order in the coupling, and we show that accounting for this changes the conclusions from the fixed background case. We used a redefinition of the metric under which, at first order, quadratic gravity with a Maxwell field becomes Einstein--Maxwell theory with a different Newton constant and a quartic interaction of the gauge field, so that the entanglement entropy is again the area of an extremal surface. In these variables the fixed-background result is the effect of the redefinition on the uncorrected solution, without the change of the solution. We constructed the first-order charged solution and compared it with Einstein--Maxwell theory with the same $C_T$, which is also the normalization of the $c$-function. The sign of the correction then depends on which quantities are held fixed. For positive coupling, the entanglement entropy of every region increases at fixed energy and charge densities and decreases at fixed temperature and charge density, where the correction has the same sign as the fixed-background result but is much smaller. At fixed temperature and chemical potential the sign depends on the size of the region. We showed analytically that at small widths the correction is set by the change of the energy density and at large widths by the change of the thermal entropy density, so the different signs follow from the thermodynamics of each ensemble. The corrections to the $c$-function however, whether positive or negative, do not change its monotonic behaviour in any ensemble, as long as $4aq<1$. The broader lesson is that, once higher-curvature terms are included, the entanglement entropy of a region depends mainly on how those terms change the energy and entropy of the state at fixed boundary data. A calculation on a fixed background therefore does not determine the size or the sign of the correction for a state of the quadratic theory, and the sign itself depends on which quantities are held fixed.
	
	Our $c$-function results are restricted to static, connected strip surfaces (although the signs of the correction in Sec.~\ref{sec:frame-entanglement} hold for regions of any shape) and to backgrounds described by a single metric function, and the classification we consider does not address whether other extrema of the corrected functional exist or which one dominates. A natural extension is to other entangling regions such as discs, whose universal terms are tied to the sphere free energy and are sensitive to the Euler term. Considering time-dependent states (where the covariant prescription applies) and cubic and higher-order theories (where the entropy functional depends on how the conical singularity is regularized) are also natural extensions. Finally, it would be interesting to test in other charged or anisotropic states whether the dependence of the sign of the correction on the choice of fixed quantities is a general feature of higher-curvature corrections to holographic entanglement.
	
	\acknowledgments
	We thank Niayesh Afshordi for useful discussions. This research was
supported in part by Perimeter Institute for Theoretical Physics. Research at
Perimeter Institute is supported in part by the Government of Canada through the Department of Innovation, Science and Economic Development and by the Province of Ontario through the Ministry of Colleges and Universities. R.L. is supported by the Natural Sciences and Engineering Research Council of Canada (NSERC). Claude Opus 5.5, Claude Fable 5.2 and ChatGPT 6 were used to assist with verifying derivations and numerical code, and suggesting edits to the text for clarity and presentation. The authors verified any output and take full responsibility for the contents of this work.
	\appendix
	
	\section{Solving for the Einstein frame metric function}
	\label{app:bulk}
	In this appendix we solve the field equations of Eq.~\eqref{einstein-frame-action} for the ansatz \eqref{frame-ansatz} to first order in $a$. For this ansatz $F_{\mu\nu}F^{\mu\nu}=-2z^4\phi'^2/L^4$, where a prime means $\mathrm d/\mathrm d z$, and for a purely electric field we have that $T_{\mu\nu}T^{\mu\nu}=\tfrac14(F_{\mu\nu}F^{\mu\nu})^2$. The matter part of the Lagrangian in Eq.~\eqref{einstein-frame-action} is therefore
	\begin{equation}
		-\frac14F_{\mu\nu}F^{\mu\nu}+4\pi G\,aL^2\,T_{\mu\nu}T^{\mu\nu}=\frac{z^4\phi'^2}{2L^4}+\frac{4\pi G\,a\,z^8\phi'^4}{L^6}\ .
	\end{equation}
	Since $\sqrt{-\tilde g}=L^4/z^4$, Maxwell's equations become $\partial_z\big(\phi'+16\pi G\,a\,z^4\phi'^3/L^2\big)=0$. We set the conserved quantity in brackets equal to $-\rho$, where $\rho$ is the charge density, so that $\rho=-\phi'$ at $a=0$ as before. At first order we can use $\phi'=-\rho$ in the term proportional to $a$, which gives $\phi'=-\rho+16\pi G\,a\,z^4\rho^3/L^2$. With $4\pi G\rho^2z^4/L^2=qu^4$ this is Eq.~\eqref{frame-gauge}.
	
	For a Lagrangian that depends on the field strength only through $F_{\rho\sigma}F^{\rho\sigma}$, the stress tensor is $-4\,\partial_{F^2}\mathcal L_{\rm m}\,F_{\mu\rho}F_\nu{}^\rho+g_{\mu\nu}\mathcal L_{\rm m}$, where $\mathcal L_{\rm m}$ is the matter Lagrangian and $\partial_{F^2}$ is the derivative with respect to $F_{\rho\sigma}F^{\rho\sigma}$. Here $\mathcal L_{\rm m}=-\tfrac14F^2+\pi G\,aL^2(F^2)^2$, with $F^2=F_{\rho\sigma}F^{\rho\sigma}$, and $F_{t\rho}F^{t\rho}=F_{z\rho}F^{z\rho}=\tfrac12F^2$. This gives
	\begin{equation}
		T^t{}_t=T^z{}_z=\frac14F^2-3\pi G\,aL^2(F^2)^2=-\frac{z^4\phi'^2}{2L^4}-\frac{12\pi G\,a\,z^8\phi'^4}{L^6}\ .
	\end{equation}
	Inserting Eq.~\eqref{frame-gauge}, with $\phi'^2=\rho^2(1-8aqu^4)$ and $4\pi G\rho^2z^4/L^2=qu^4$, we find
	\begin{equation}
		8\pi G_{\rm eff}\,T^t{}_t=-\frac1{L^2}\Big(qu^4(1-8aqu^4)+6aq^2u^8\Big)=-\frac{qu^4-2aq^2u^8}{L^2}\ .
	\end{equation}
	For the ansatz \eqref{frame-ansatz} one finds $\tilde G^t{}_t+\Lambda_0=\tilde G^z{}_z+\Lambda_0=(3\tilde f-z\tilde f'-3)/L^2$, so both equations reduce to
	\begin{equation}
		3\tilde f-z\tilde f'-3=-qu^4+2aq^2u^8\ .
	\end{equation}
	The solutions of the homogeneous equation are proportional to $z^3$. Substituting $\tilde f=1+c_4u^4+c_8u^8$ gives $-c_4u^4-5c_8u^8$ on the left, so $c_4=q$ and $c_8=-\tfrac25aq^2$. Fixing the coefficient of $u^3$ by $\tilde f(z_h)=0$ gives Eq.~\eqref{einstein-frame-metric}.

	\section{Nonlinear Dong-Camps surfaces on a fixed background}
	\label{app:nonlinear}
	In this appendix we give the full fourth-order surface equation \eqref{lagrangian-full-shape} on the fixed charged background \eqref{rn-z} and its boundary conditions, and compare the solutions at finite coupling with the first-order results of Secs.~\ref{sec:displacement} and~\ref{sec:fixed-first-order}. As discussed in Sec.~\ref{sec:surfaces}, solving this equation at finite coupling is only consistent if Eq.~\eqref{action} is treated as an exact theory, so we use the solutions primarily to check our first-order expansion.
	
	Writing $f=f_q(z)$, $f_n=\mathrm d^nf_q/\mathrm d z^n$ and $w=z'^2/f$, the Euler--Lagrange equation \eqref{lagrangian-full-shape} of the functional \eqref{factorizedlag} is
	\begin{equation}
		0=\frac{1+w}{z^2}\big[z''-G(z,z')\big]
		+g_{23}\left[z''''+Bz'''+A_3(z'')^3+A_2(z'')^2+A_1z''+A_0+\mathcal Q\right]\ ,
		\label{full-fourth-order-ode}
	\end{equation}
	with $G$ as in Eq.~\eqref{z-geometry} and
	\begin{align}
		B={}&\frac{z'\left[-10z''+f_1(3w-2)\right]}{f(1+w)}\ ,\nonumber\\
		A_3={}&\frac{5(6w-1)}{2f(1+w)^2}\ ,\nonumber\\
		A_2={}&-\frac{3f_1(2-21w+12w^2)}{4f(1+w)^2}\ ,\nonumber\\
		A_1={}&-\frac{2f(1+w)}{z^2}+\frac{f_1(2-w)}{z}
		+\frac{f_2w(2w-3)}{1+w}
		+\frac{3f_1^2w(2w^2-21w+12)}{8f(1+w)^2}\ ,\nonumber\\
		A_0={}&-\frac{4f^2(1+w)^2}{z^3}
		+\frac{2ff_1(1+w)^2}{z^2}
		+\frac{ff_2w(1+w)}{z}
		-\frac12ff_3w^2\nonumber\\
		&+\frac{f_1^2w(w-2)}{2z}
		-\frac{f_1f_2w^2(w-9)}{4(1+w)}
		+\frac{5f_1^3w^2(w-6)}{16f(1+w)^2}\ ,\nonumber\\
		\mathcal Q={}&\frac{qz}{z_h^4}\left[2z(1-2w)z''
		+4f(1+w)(1+2w)+zf_1w(2w-1)\right]\ .
	\end{align}
	
	For $g_{23}\ne0$ the equation is fourth order and needs four boundary conditions, which follow from the boundary terms of the variation. On the half strip $0\le x\le\ell/2$,
	\begin{equation}
		\delta\int_0^{\ell/2}\mathcal L\,\mathrm d x=\int_0^{\ell/2}E[z]\,\delta z\,\mathrm d x
		+\left[\left({\mathcal L}_{,z'}-\frac{\mathrm d}{\mathrm d x}{\mathcal L}_{,z''}\right)\delta z+{\mathcal L}_{,z''}\,\delta z'\right]_0^{\ell/2},
		\qquad
		{\mathcal L}_{,z''}=-\alpha g_{23}\frac{L^3\sqrt{f}}{z\,(f+z'^2)}\,K\ .
	\end{equation}
	At the cutoff we fix $z(\ell/2)=z_{\mathrm{UV}}$, so that $\delta z=0$ there, and leave the slope free, so the boundary term vanishes only if $K(\ell/2)=0$. At the center a smooth symmetric solution has $z'(0)=z'''(0)=0$, and the boundary terms from the two halves of the strip cancel. The boundary conditions are therefore
	\begin{equation}
		z'(0)=z'''(0)=0,\qquad
		z(\ell/2)=z_{\mathrm{UV}},\qquad K(\ell/2)=0\ .
	\end{equation}
	We take the solution that reduces to the RT surface as $g_{23}\to0$, although this does not rule out other solutions with lower entropy. The first-order surface $z_0+g_{23}\eta$ satisfies only two of these conditions and has $K=O(g_{23})$ at the cutoff, so the nonlinear and first-order surfaces differ in a thin layer near the cutoff whose width shrinks with the coupling.
	
	To obtain the $c$-function we use the analogue of Eq.~\eqref{rt-beltrami} for a Lagrangian with second derivatives. Since $\overline{\mathcal L}$ does not depend explicitly on $x$,
	\begin{equation}
		\mathcal B=\overline{\mathcal L}
		-z'\overline{\mathcal L}_{,z'}-z''\overline{\mathcal L}_{,z''}
		+z'\frac{\mathrm d}{\mathrm d x}\overline{\mathcal L}_{,z''}
	\end{equation}
	is constant along a solution. Moving an endpoint by $\delta b$ at fixed $z_{\mathrm{UV}}$ changes the entropy of that half of the surface by $\mathcal B\,\delta b$, since $\overline{\mathcal L}_{,z''}$ vanishes at the cutoff. Each endpoint moves by $\mathrm d\ell/2$, so
	\begin{equation}
		\bar C_{\mathrm D}=\beta\ell^2\mathcal B\ ,
		\label{dong-cfunction}
	\end{equation}
	which reduces to Eq.~\eqref{rt-cfunction} at $g_{23}=0$, where $\mathcal B=1/z_*^2$. Since the nonlinear surfaces are computed at a finite cutoff, we compare them with RT surfaces at the same cutoff, for which the lower limits of the integrals in Eqs.~\eqref{rt-width} and~\eqref{explicit-J1} become $z_{\mathrm{UV}}/z_*$.
	
\begin{figure}[h]
		\centering
		\hspace{1.5cm}\includegraphics[width=0.9\textwidth]{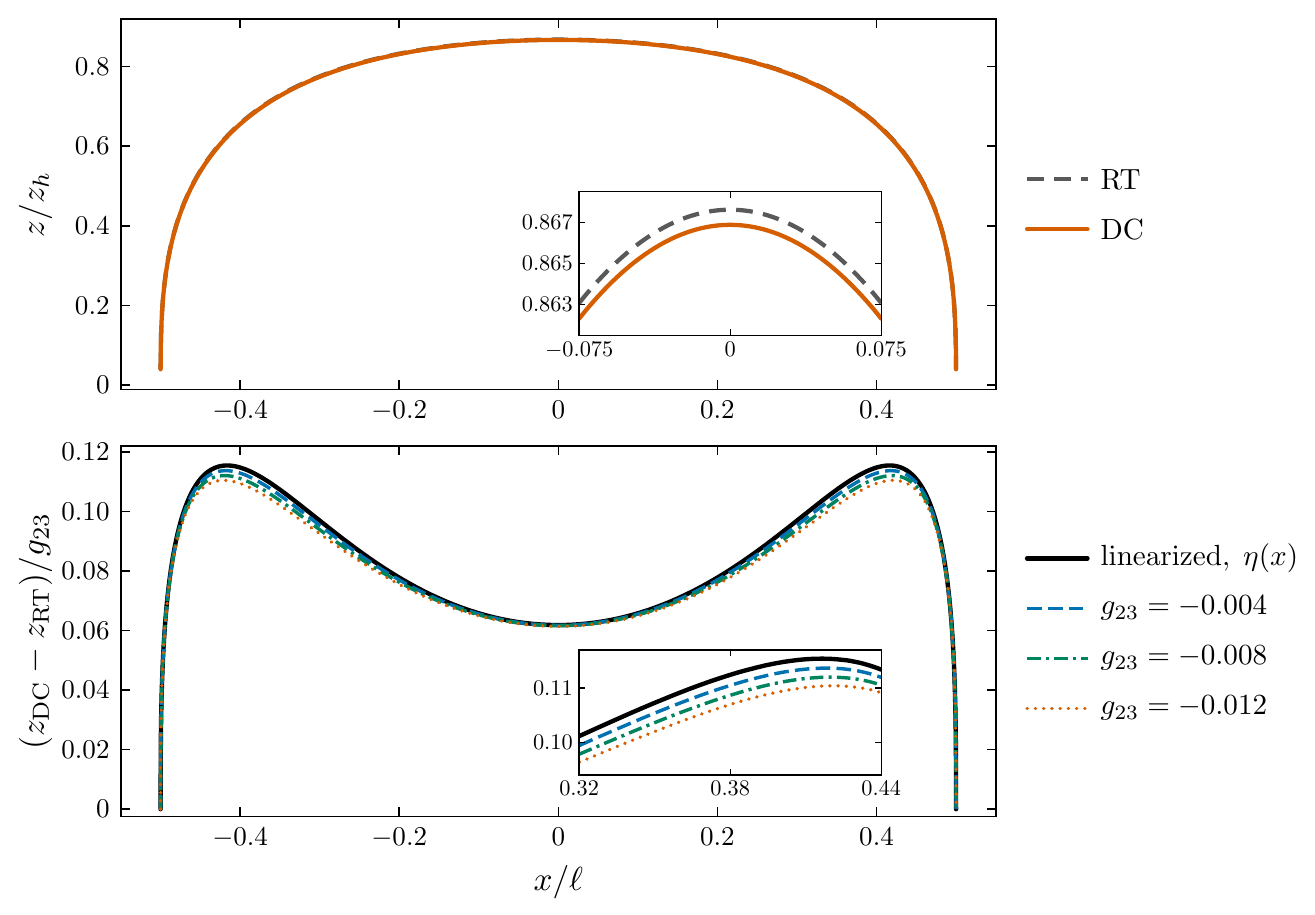}
		\caption{Strip surfaces in the fixed charged (Reissner-Nordstr\"om) background, with $L=z_h=1$, $q=0.5$, $\ell T_0=0.30$, and $z_{\mathrm{UV}}=0.04$. The horizontal axis is $x/\ell$.
			(a) Dong-Camps and RT surfaces at $g_{23}=-0.012$. The inset shows the separation near the turning point.
			(b) The difference between the Dong-Camps and RT surfaces divided by $g_{23}$, for $g_{23}=-0.004,-0.008,-0.012$, approaching the first-order displacement $\eta(x)$. }
		\label{fig:profiles}
	\end{figure}

	We solve Eq.~\eqref{full-fourth-order-ode} numerically using Newton's method on a grid, starting from the RT surface and increasing $|g_{23}|$ in small steps. For small values of $g_{23}$ the Dong-Camps surface is given by $z_0+g_{23}\eta$, where $\eta$ is the solution to Eq.~\eqref{linearized}. Away from small coupling we solve the full equation \eqref{full-fourth-order-ode} numerically, which gives the colored curves in Fig.~\ref{fig:profiles}.
    
     For the negative values of $g_{23}$ considered here, the Dong-Camps surface lies slightly closer to the boundary than the RT surface. The lower panel shows that the rescaled displacement $(z_{\mathrm D}-z_0)/g_{23}$ approaches $\eta(x)$ as $|g_{23}|$ decreases. We also evaluate the $c$-function using Eq.~\eqref{dong-cfunction}. For $g_{23}=-0.012,-0.008$ and $-0.004$, we obtain $(\bar C_{\mathrm D}-\bar C_{\mathrm{RT}})/g_{23}=-1.4903,-1.4909$ and $-1.4916$, respectively, approaching the first-order prediction $\mathcal C_1=-1.4923$ of Eq.~\eqref{c-first-order} evaluated at the same cutoff.

\end{document}